\documentclass[preprint,12pt]{elsarticle}
\usepackage[T1]{fontenc}
\usepackage[utf8]{inputenc}
\usepackage{lmodern}
\usepackage{amsmath,amssymb,amsthm}
\usepackage{graphicx,booktabs,xcolor,tikz}
\usepackage{pdfpages}
\usetikzlibrary{arrows.meta,positioning}
\usepackage[colorlinks=true,allcolors=blue!50!black]{hyperref}
\graphicspath{{figures/}}
\newtheorem{theorem}{Theorem}
\newtheorem{lemma}[theorem]{Lemma}
\newtheorem{corollary}[theorem]{Corollary}
\newtheorem{proposition}[theorem]{Proposition}
\theoremstyle{remark}

\newcommand{\so}{s_0^*}\newcommand{\sone}{s_1^*}\newcommand{\is}{i^*}
\newcommand{\w}{\hat w}

\journal{Physica D: Nonlinear Phenomena}
\biboptions{sort&compress}

\usepackage{booktabs}
\begin{document}
\begin{frontmatter}
\title{Spatial self-organization induced by two-stage contagion}
\author[upm]{Francisco J. Mu\~noz\corref{cor1}}
\ead{fcomunoz@alumnos.upm.es}
\author[upm]{Juan Carlos Nu\~no}
\cortext[cor1]{Corresponding author}
\address[upm]{Departamento de Matem\'atica Aplicada, Universidad Polit\'ecnica de Madrid, 28040 Madrid, Spain}

\begin{abstract}
In many contagion processes a first contact leaves a host in a latent, or primed, state that changes its response to later contacts. Can this memory of previous contacts generate spatial self-organization in an otherwise homogeneous population of mobile agents? We study a minimal spatial model of contact-history-dependent activation, with local contacts and state-dependent mobility: a contact makes a naive host infectious with probability $p$ and latent otherwise, and latent hosts become infectious after a further contact or spontaneously. The parameter $p$ connects two-stage ($p=0$) and one-stage ($p=1$) contagion continuously. In the mean-field limit, with full immunity after recovery, we show that the second contact creates a local positive feedback: a local excess of infectious hosts creates latent hosts around it and then activates them. Without the second contact an excess at most reproduces itself in this model, in which every contact acts at a constant rate, and latency alone does not change this. The mobility contrast needed for a stationary diffusion-driven instability grows approximately as $1/f^2$, where $f$ is the share of cases produced by a second contact, with a prefactor set by the endemic equilibrium. As $p$ increases the instability disappears at a value $p_T<1$, and the patterns end continuously or, with stronger reinfection, with hysteresis. In finite populations the patterns help the infection to invade and to persist where a well-mixed population cannot, and replace the outbreak cycles of the well-mixed model.

\end{abstract}

\begin{keyword}
two-stage contagion \sep contact-history-dependent activation \sep spatial self-organization \sep state-dependent mobility \sep Turing instability \sep agent-based model
\end{keyword}
\end{frontmatter}

\section{Introduction}

Many contagion processes involve intermediate states in which a previous exposure changes the response to later contacts. In conventional one-stage contagion a single contact can make a host infectious. In sequential, or two-stage, contagion a first contact may only leave the host in a latent, or primed, state, from which it becomes infectious after a further contact or spontaneously. Models in which the effect of a contact depends on earlier ones have discontinuous transitions \citep{Dodds2004,Dodds2005,Janssen2004}, a memory of the accumulated exposure is enough to turn simple contagion into complex contagion, with discontinuous transitions, bistability and hysteresis \citep{Hoffmann2019}, adoption that requires exposure to several sources is the defining feature of complex contagion \citep{Centola2007}, and with renewal of the population two-stage contagion brings bistability and oscillations that one-stage models lack \citep{Katriel2019}. The first contact leaves a memory, and when hosts move slowly that memory stays where the exposure happened.

Contagion is rarely spread evenly in space, and part of that organization can come from its own dynamics. The best known route is the diffusion-driven instability of \citet{Turing1952}: a uniform state that is stable without movement becomes unstable when the species involved move at different speeds \citep{Murray2003,Cross2009}. In epidemic models such instabilities have been obtained by putting a nonlinearity into the incidence function or the recovery rate \citep{Sun2012,Sun2016,ElKhateeb2025}, with saturated infection \citep{Wang2018}, with saturated incidence and spatially heterogeneous transmission \citep{Peter2026}, and in networks of populations in which an infection needs a simultaneous exposure to several infected hosts \citep{Guo2024,Li2026,Zhao2026}. \citet{Singh2026} find them in a stochastic model with reinfection, but there reinfection is the return of recovered hosts to the susceptible class, which tends to suppress the patterns. The closest precedent is the model of two cooperating infections of \citet{Chen2019}, in which an infection with one agent changes the susceptibility to the other. There patterns need susceptible hosts that move faster, a single infection does not form them, and they show hysteresis and persist where the homogeneous endemic state no longer exists.

Here we ask whether the sequential structure of a single contagion process can itself generate spatial self-organization: can the memory of previous contacts organize an otherwise homogeneous population of mobile agents? We study a minimal spatial model of contact-history-dependent activation, in which every contact acts at a constant rate and agents move with a mobility that depends on their state. The probability $p$ that one contact is enough connects one-stage ($p=1$) and two-stage ($p=0$) contagion continuously, so the question can be answered quantitatively. We show that the activation of latent hosts by further contacts provides a local feedback that can destabilize the homogeneous endemic state, that its strength is set by the share of cases due to a second contact, and that it disappears before contagion becomes purely one-stage. We then follow how this transition changes the nonlinear patterns, and what the patterns do to the invasion and persistence of contagion in finite populations.

The model was originally motivated by tuberculosis, but it is not intended to reproduce its transmission. Tuberculosis is a well-documented case of the architecture: most people infected with \emph{Mycobacterium tuberculosis} never become ill, a fraction progresses soon after infection, and the others may do so much later, spontaneously or after a new exposure \citep{Vynnycky1997,Blower1995}. Exogenous reinfection can produce a backward bifurcation \citep{Feng2000} and, in a companion paper, outbreaks separated by silences so deep that, without reactivation, a well-mixed finite population loses the infection \citep{MunozTB}. On a lattice of immobile hosts, \citet{Schinazi2003} proved that a primary infection followed by an exogenous one can sustain the infection without reactivation where the mean-field model cannot. We use tuberculosis to choose orders of magnitude and to illustrate the mechanism, and we keep apart what is established for it (latent infection, reactivation and exogenous reinfection) from what is an assumption of our model (contacts with whoever passes by, state-dependent Brownian motion, full immunity after recovery). Other ingredients have been studied separately: contact networks make the effects of reinfection local \citep{Cohen2007}, the reinfection threshold separates annular from compact growth in spatial models with partial immunity \citep{Stollenwerk2010,Grassberger1997}, illness reduces contacts \citep{VanKerckhove2013}, and transmission and mobility that depend on the state of the host have been studied for travelling waves \citep{Guan2026} and, with patches or travel between cities, in tuberculosis \citep{Moreno2017,Kasereka2024}.

Table~\ref{tab:new} places this work with respect to the literature. Memory of previous contacts, the difference between one-stage and two-stage contagion, nonlinear transitions and spatially structured contagion have all been studied, and so have diffusion-driven instabilities in other contagion models. The closest explicitly spatial precedent is our own cellular automaton of two-stage contagion, in which hosts do not move \citep{Meacci2025}. What is specific to the present model is the combination of an explicit intermediate state, which carries the memory of the first contact, with a mobility that depends on that state. This combination yields a Turing-type mechanism that we can attribute to second-contact activation and quantify through the share of second-contact cases.

\begin{table}[t]\centering\small
\caption{What is known and what this work adds.}\label{tab:new}
\begin{tabular}{@{}p{.24\textwidth}p{.34\textwidth}p{.36\textwidth}@{}}
\toprule
Aspect & Previous work & This work\\
\midrule
Memory of previous contacts & Accumulated dose or load, thresholds \citep{Dodds2004,Dodds2005,Hoffmann2019} & An explicit intermediate (latent) state, carried by mobile agents\\
One-stage versus two-stage contagion & Well-mixed or network models \citep{Dodds2004,Katriel2019,MunozTB} & Continuous control through $p$, in space\\
Nonlinear transitions & Discontinuous transitions, bistability, hysteresis \citep{Janssen2004,Hoffmann2019,Katriel2019} & Spatial bifurcations: patterns lost continuously or with hysteresis\\
Spatially structured contagion & Networks, lattices and a cellular automaton without mobility \citep{Centola2007,Schinazi2003,Cohen2007,Meacci2025} & Mobile agents with state-dependent mobility\\
Diffusion-driven instability & From nonlinear incidence or recovery, or interacting infections \citep{Sun2012,Wang2018,Chen2019,Guo2024} & From second-contact activation, with every contact acting at a constant rate\\
Mobility threshold & Conditions on ratios of diffusion coefficients \citep{Murray2003} & Approximate law $D_0^c\propto f^{-2}$ with an explicit prefactor\\
Persistence of patterns & Patterns sustained by demographic noise \citep{Butler2009,Biancalani2010} & Memory, invasion and persistence of spots in finite populations\\
\bottomrule
\end{tabular}
\end{table}

The paper follows the order mechanism, threshold, spatial organization and dynamical consequences. Section~\ref{sec:model} defines the model and its mean-field limit. Section~\ref{sec:theory} shows why a second contact creates a spatial feedback and tests the mechanism directly, comparing reinfection and reactivation at equal equilibrium. Section~\ref{sec:ps} asks how much second-contact transmission is needed, Section~\ref{sec:p} follows the patterns from two-stage to one-stage contagion, and Section~\ref{sec:outbreaks} studies their memory and their effect on invasion and persistence. Section~\ref{sec:robust} discusses the assumptions. We separate results of four kinds: statements about the linear stability of the uniform state, which are proved (proofs in \ref{app:proofs}); leading-order formulas, which are compared with the exact linear threshold; properties of finite-amplitude patterns, obtained by solving the mean-field equations numerically; and fluctuations, invasion and extinction, observed in stochastic simulations. Numerical checks and secondary analyses are in the Supplementary Material.

\section{Model: from one-stage to two-stage contagion}\label{sec:model}

\subsection{Agent-based model}

\begin{figure}[!tp]\centering
\resizebox{\textwidth}{!}{%
\begin{tikzpicture}[>=Latex,font=\small,
 st/.style={circle,draw,thick,minimum size=10mm,inner sep=0pt}]
 \node[st,fill=blue!12] (s0) at (0,0) {$S_0$};
 \node[st,fill=orange!20] (s1) at (2.6,-1.9) {$S_1$};
 \node[st,fill=red!25] (i) at (5.2,0) {$I$};
 \node[st,fill=gray!20] (r) at (8.0,0) {$R$};
 \draw[->,thick] (s0) -- node[above] {$p\lambda$} (i);
 \draw[->,thick] (s0) -- node[below left=-2pt] {$(1-p)\lambda$} (s1);
 \draw[->,thick] (s1) -- node[below right=-2pt] {$\sigma\lambda+\kappa\theta$} (i);
 \draw[->,thick] (i) -- node[above] {$1-\kappa$} (r);
 \draw[->,thick,dashed] (r) to[bend left=38] node[below right=-1pt] {$(1-p)\sigma_R\lambda$} (s1);
 \draw[->,thick,dashed] (r) to[bend right=45] node[above] {$p\sigma_R\lambda$} (i);
 \node[font=\bfseries] at (-.9,1.5) {a};
 \begin{scope}[shift={(10.3,-1.9)}]
  \node[font=\bfseries] at (-.2,3.4) {b};
  \draw[rounded corners=2pt] (0,0) rectangle (3.4,3.0);
  \draw[red!70,dashed] (1.6,1.5) circle (.85);
  \fill[red!80!black] (1.6,1.5) circle (2.6pt); \node[font=\scriptsize] at (1.82,1.28) {$I$};
  \fill[orange!90!black] (1.15,1.85) circle (2.3pt); \draw[->] (1.15,1.85) -- +(.18,.13);
  \fill[blue!70!black] (.45,.6) circle (2.3pt); \draw[->] (.45,.6) -- +(1.0,-.28);
  \fill[blue!70!black] (2.9,2.5) circle (2.3pt); \draw[->] (2.9,2.5) -- +(-1.0,.2);
  \fill[gray] (2.85,.75) circle (2.3pt); \draw[->] (2.85,.75) -- +(.15,.95);
  \draw[<->] (1.6,1.5) -- node[right,font=\scriptsize,inner sep=1pt] {$r$} (1.6,2.35);
 \end{scope}
\end{tikzpicture}}
\caption{The model. (a) States and transitions; every class also dies at rate $\kappa$ and is replaced by a naive host (not drawn). Dashed: reinfection of recovered hosts, only in the Supplementary Material. (b) An infectious agent (red) exposes the agents within the contact radius $r$. Arrows: random steps, whose length depends on the state: long for naive (blue) and recovered (grey) hosts, short for latent hosts (orange), none for infectious hosts in the reference case.}\label{fig:model}
\end{figure}
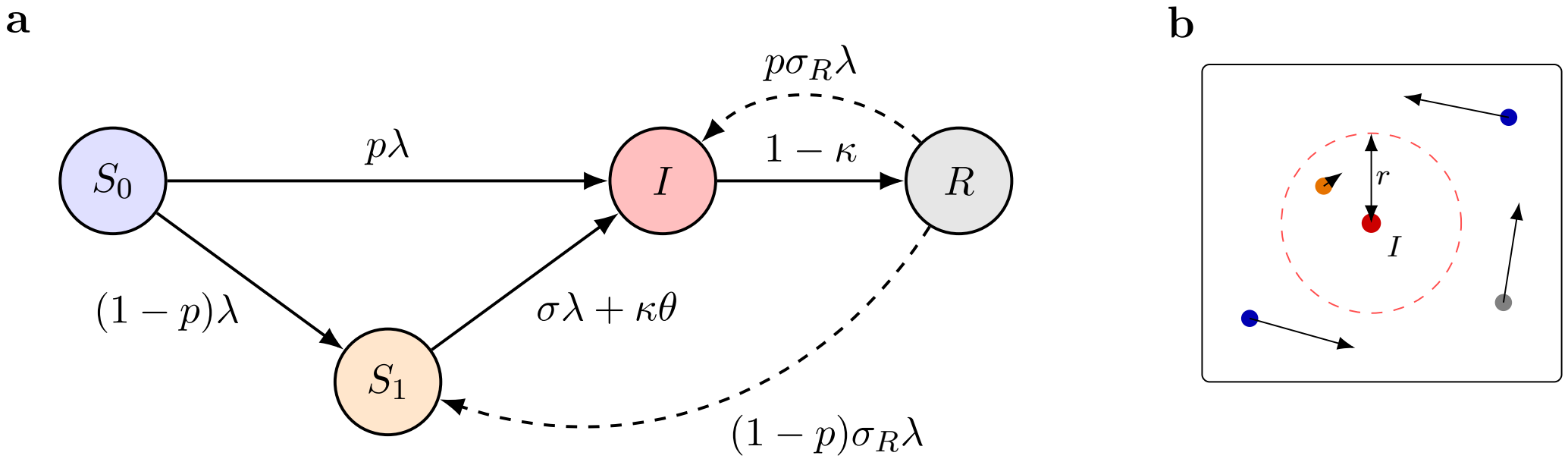

$N$ agents live on a square torus. Each is naive ($S_0$), latent ($S_1$; exposed once, or primed, but not infectious), infectious ($I$) or recovered ($R$). An infectious agent exposes the agents within a contact radius $r$, which contains $\bar k$ agents on average. We measure time in units of the mean duration of the infectious period, $1/(\gamma+\mu)$, where $\gamma$ is the recovery rate and $\mu$ the natural death rate, and lengths in units of $r$. The parameters are
\begin{equation}
\delta=\frac{\beta}{\gamma+\mu},\qquad \varepsilon=\frac{\mu}{\gamma},\qquad \kappa=\frac{\mu}{\gamma+\mu}=\frac{\varepsilon}{1+\varepsilon},\qquad \theta=\frac h\mu ,
\end{equation}
where $\beta$ is the contact rate, $h$ the reactivation rate and $\delta$ the number of infections that a case would cause in a naive population. An agent with $n_I$ infectious agents within its radius is exposed at rate $\lambda=\delta n_I/\bar k$. The transitions are those of \citet{MunozTB} without disease-induced mortality (Fig.~\ref{fig:model}a): a contact turns a naive agent into an infectious one with probability $p$ (primary progression) and into a latent one otherwise; latent agents become infectious by reinfection at rate $\sigma\lambda$ or by reactivation at rate $\kappa\theta$; infectious agents recover. We say that a case is due to one contact if it comes from primary progression, to a second contact if it comes from reinfection, and to reactivation otherwise. In the main model recovered agents are fully immune, $\sigma_R=0$; in the extension of Supplementary Section~S8 they are reinfected at rate $\sigma_R\lambda$, so that $\sigma_R$ is their susceptibility relative to that of naive hosts. Every agent dies at rate $\kappa$ and is replaced by a naive one at a uniformly random position, so $N$ is constant.

Between transitions agents perform Brownian motion with a diffusion coefficient that depends on their current state: $D_0$ for naive, $D_1$ for latent, $D_I$ for infectious and $D_R$ for recovered agents (Fig.~\ref{fig:model}b). In units of $r^2(\gamma+\mu)$, an agent with diffusion coefficient $D$ moves a root-mean-square distance $2\sqrt D$ radii during the mean infectious period. Unless stated otherwise healthy hosts are equally mobile, $D_R=D_0$.

\paragraph{Simulation} Time advances in steps $\Delta t=0.1$. In each step (i) every agent adds up the exposure from the infectious agents within its radius; (ii) it makes at most one transition, drawn from competing exponential risks with rates constant during the step; (iii) it takes a Gaussian step of variance $2D\Delta t$ per coordinate with the mobility of its \emph{new} state. The order of (ii) and (iii) matters: if a newly infected host still takes one step with the mobility of a healthy host, the new infection is displaced by about $\sqrt{2D_0\Delta t}$ radii per coordinate (more than three for $D_0=50$), which artificially blurs the spots and can suppress them. The code is written in C and finds neighbours with cell lists \citep{Allen2017}.

Because the rates are frozen during a step, the linear thresholds of the simulated scheme differ slightly from those of the continuous-time equations below. We derived the linear theory of the scheme itself (Supplementary Section~S1); where theory and simulations are compared, the figures show both boundaries.

\subsection{Mean-field equations}

When each contact area holds many agents ($\bar k\gg1$), fluctuations become small and the densities, normalised so that the mean total density is one, follow deterministic equations, as for well-mixed jump processes \citep{Kurtz1970}:
\begin{equation}\label{eq:pde}
\begin{aligned}
\partial_t s_0&=D_0\nabla^2 s_0+\kappa-\lambda s_0-\kappa s_0,\\
\partial_t s_1&=D_1\nabla^2 s_1+(1-p)\lambda(s_0+\sigma_R r)-\sigma\lambda s_1-\kappa(1+\theta)s_1,\\
\partial_t i&=D_I\nabla^2 i+p\lambda(s_0+\sigma_R r)+\sigma\lambda s_1+\kappa\theta s_1-i,\\
\partial_t r&=D_R\nabla^2 r+(1-\kappa)i-\sigma_R\lambda r-\kappa r,
\end{aligned}
\qquad \lambda=\delta\, w*i ,
\end{equation}
Here $w$ is the contact kernel, the uniform disc of radius one normalised to unit area, and $w*i$ is the mean density of infectious agents within the contact radius. Only one property of $w$ enters the analysis: its Fourier transform $\w(k)$, which says how much a sinusoidal pattern of wavenumber $k$ is smoothed out by averaging over a disc. It equals one at $k=0$, never exceeds one in absolute value, and for small $k$ is $\w(k)\simeq1-k^2/8$, because the mean square of one coordinate over the unit disc is $1/4$. The theorem of Section~\ref{sec:law} uses only these properties ($\w$ continuous, $\w(0)=1$ and $\w(k)\le1$), which every non-negative contact kernel of unit area has, so it holds for any such kernel. The quantitative formulas of Section~\ref{sec:ps} also use the coefficient of $k^2$ in $\w$, and therefore depend on the kernel. For a radially symmetric kernel with $\w(k)\simeq1-\ell^2k^2/2$, where $\ell^2$ is the mean square of one coordinate over the kernel, they hold with $D_0$ replaced by $D_0/(4\ell^2)$ and with the critical wavenumber multiplied by $1/(2\ell)$; for the disc $\ell^2=1/4$. For a Gaussian kernel, $\w$ depends on $k$ only through $\ell k$, so this rescaling is exact; for set A, a Gaussian kernel with the second moment of the disc gives a threshold of $15.3$, against $15.5$ for the disc. We distinguish throughout the general mechanism from these kernel-specific numbers.

The uniform states of (\ref{eq:pde}) are those of the well-mixed model. For $\sigma_R=0$ the endemic state is $\so=1/(1+x)$, $\sone=(1-p)x/[(1+x)(\sigma x+1+\theta)]$, $\is=\kappa x/\delta$, where $x$ is the largest positive root of $\sigma x^2+(1+\theta+\sigma-\delta\sigma)x+(1+\theta)(1-R_0)=0$ and $R_0=\delta[p+(1-p)\theta/(1+\theta)]$ \citep{MunozTB}. We write $a=\delta\is$ for the force of infection at that state and $b=\sigma a+\kappa(1+\theta)$ for the total rate at which latent hosts leave their class.

\subsection{Parameters and observables}

Table~\ref{tab:par} lists the reference sets, around which we vary the parameters. They are not a calibration. Set A has the order of magnitude of untreated tuberculosis \citep{MunozTB}, with $\varepsilon$ slightly above the Hopf bifurcation of the well-mixed model \citep{Strogatz2018}, so that the homogeneous endemic state is stable and any pattern must come from space. Set B is the reference of the companion paper, for which the well-mixed model has outbreak cycles. Set C has weak reinfection and a lower $\delta$.

We describe the spatial organization of the infectious agents in three ways. The \emph{structure factor} $S(k)=N_I^{-1}\big|\sum_j e^{i\mathbf k\cdot\mathbf x_j}\big|^2$, averaged over the directions of $\mathbf k$, with the sum over the $N_I$ infectious agents at positions $\mathbf x_j$, is the standard measure of spatial correlations in liquids and of pattern formation \citep{Hansen2013,Cross2009}. It equals one for independent positions, and a pattern with spacing $\ell$ shows as a peak at $k=2\pi/\ell$. Second, let $\delta I(\mathbf x,t)$ be the relative deviation of the density of infectious agents from its spatial mean, smoothed with a Gaussian of standard deviation $1.5\,r$. Its standard deviation is the \emph{amplitude} of the pattern, and its autocorrelation
\begin{equation}\label{eq:C}
C(\tau)=\frac{\langle\delta I(\mathbf x,t)\,\delta I(\mathbf x,t+\tau)\rangle}{\langle\delta I(\mathbf x,t)^2\rangle},
\end{equation}
with $\tau$ in host lifetimes and the shot noise of the finite number of agents subtracted, measures how long the pattern stays in place. An infectious host lasts $1/26$ of a lifetime in set A, so $C(1)$ measures the memory of places and not of individuals. Where only coarse maps were stored we use instead the correlation after one lifetime of the fractions of infectious agents in $8\times8$ blocks, which we call the persistence of the pattern. Simulations have $N=1.6\times10^5$ agents and $\bar k=200$, a torus of side $50\,r$, unless stated otherwise.

\begin{table}[t]\centering\small
\caption{Parameter sets (dimensionless). All have $\sigma_R=0$ unless indicated. Mobilities are in units of $r^2(\gamma+\mu)$.}\label{tab:par}
\resizebox{\textwidth}{!}{%
\begin{tabular}{llccc}
\toprule
Symbol & Meaning & Set A & Set B & Set C \\ \midrule
$\delta$ & infections per case in a naive population & 20 & 12.5 (9.74 if $\theta=0.0325$) & 12\\
$p$ & probability of primary progression & 0.05$^*$ & 0.1 & 0 to 1\\
$\sigma$ & reinfection efficacy of latent hosts & 0.35 & 1 & 0.1\\
$\theta$ & reactivation, $h/\mu$ & 0.05 & 0 or 0.0325 & 0.05\\
$\varepsilon$ & duration of disease / host lifetime & 0.04 & 0.02 & 0.04\\
$R_0$ & basic reproduction number & 1.90 & 1.25 & 0.57 to 12\\
& homogeneous endemic state & stable & unstable (cycles) & see Fig.~\ref{fig:bif}\\ \bottomrule
\multicolumn{5}{l}{$^*$ In Section~\ref{sec:p}, 0 to 1.}
\end{tabular}}
\end{table}

\section{The mechanism: why a second contact creates a spatial feedback}\label{sec:theory}

\subsection{Linear stability in brief}

Whether the uniform endemic state breaks into spots, localized patches of high prevalence with a characteristic spacing, is decided, near that state, by small perturbations \citep{Murray2003,Cross2009}. If the equations (\ref{eq:pde}) are linearised about it, a perturbation proportional to $\cos(\mathbf k\cdot\mathbf x)$ keeps its shape and grows or decays as $e^{\Lambda t}$, where the growth rates $\Lambda(k)$ are the eigenvalues of a $3\times3$ matrix $M(k)$ (\ref{app:proofs}). The uniform state is unstable to spatial perturbations if some $\Lambda(k)$ with $k>0$ is positive. If that $\Lambda$ is real the instability is stationary, of the Turing type: the perturbation grows in place and forms a pattern with wavelength $2\pi/k$. A real eigenvalue passes through zero exactly when $\det M(k)$ changes sign, which is the condition we use. In this linear theory unequal mobilities are needed, as in any Turing instability \citep{Murray2003}. If all classes diffuse with the same coefficient $D$, $M(k)$ is its value without movement minus $Dk^2$ times the identity, so diffusion only lowers every growth rate by $Dk^2$, and a stationary pattern would require the uniform state to be unstable at some $k>0$ already without movement. We have not proved that this is impossible, but in 17\,568 random parameter sets with a stable uniform endemic state the eigenvalues of $M(k)$ without movement had negative real parts at every $k>0$, so none of them is unstable for any common $D$.

\subsection{A local excess with one or with two stages}\label{sec:why}

The mechanism can be seen without any matrix in the limit that most favours spots: naive and recovered hosts move so fast ($D_0=D_R\to\infty$) that their density stays uniform, and latent hosts do not move ($D_1=0$). Consider a small stationary excess of infectious hosts, $i'\cos(\mathbf k\cdot\mathbf x)$. It raises the force of infection by $\lambda'=\delta\w(k)\,i'$. Latent hosts stay where they are, so their excess $s_1'$ balances gains and losses locally:
\begin{equation}\label{eq:s1p}
b\,s_1'=\lambda'\left[(1-p)\so-\sigma\sone\right].
\end{equation}
The first term counts the new latent hosts created by the extra contacts, and the second the latent hosts that the same contacts make infectious, which leave the class. The excess of infectious hosts produced per unit time, divided by their rate of loss, $1+D_Ik^2$ (recovery or death, plus diffusion), is
\[
\Gamma(k)\,i'=\frac{\lambda'\left(p\so+\sigma\sone\right)+(\sigma a+\kappa\theta)\,s_1'}{1+D_Ik^2}.
\]
At the endemic state every case causes, directly or after latency, exactly one infection of a naive host,
\begin{equation}\label{eq:id}
\delta\so\left[p+(1-p)\frac{\sigma a+\kappa\theta}{b}\right]=1,
\end{equation}
which follows from the balance of $s_1$ and $i$ (\ref{app:proofs}). Using (\ref{eq:s1p}) and (\ref{eq:id}), and $b-\sigma a-\kappa\theta=\kappa$,
\begin{equation}\label{eq:gain}
\Gamma(k)=\frac{\w(k)\,(1+m)}{1+D_Ik^2},\qquad m=\frac{\sigma\delta\kappa\,\sone}{b}=\frac{\kappa}{b}\,f,\qquad f=\sigma\delta\sone .
\end{equation}
The quantity $\Gamma(k)$ is a stationary feedback factor, not a growth rate: it compares the cases that a fixed excess produces with those that it loses. The condition $\Gamma(k)>1$ for some $k$ identifies a stationary instability in this limiting regime, where it coincides with the condition $\det M(k)>0$ of Section~\ref{sec:theory}; the growth rates themselves are the eigenvalues of the linearised system (\ref{app:proofs}). Here $f=\sigma a\sone/\is$ is the share of cases produced by a second contact, and $\kappa/b$ the probability that a latent host dies without becoming infectious.

Equation (\ref{eq:gain}) contains the mechanism. With one stage ($p=1$, so $\sone=0$) or without reinfection ($\sigma=0$), $m=0$ and $\Gamma\le1$: new cases are proportional to the local number of infectious hosts, an excess reproduces itself at best, and the finite contact radius, which spreads new cases out, makes it decay. Latency alone does not change this, because latent hosts created by an excess and activated by reactivation are also proportional to it and only delay its effect. With two stages the excess acts twice: it creates latent hosts around it and it activates them faster. The net gain is the fraction $\kappa/b$ of latent hosts that would otherwise have died latent; the others would have become infectious anyway, only later. New cases then grow locally more than in proportion to the old ones, $\Gamma(0)=1+m>1$, and a wide enough excess grows. Latent hosts are thus necessary as the memory of the first contact, but not sufficient: the second contact turns that memory into a feedback. More generally, what is needed is a class of previously infected hosts that stays near the spot and responds to new exposures. With imperfect immunity, slowly moving recovered hosts that can be reinfected play the same role (Supplementary Section~S8).

\subsection{A direct test: the same equilibrium reached by different routes}

If the feedback comes from how latency ends, two populations with the same uniform equilibrium should differ in space when one leaves latency by reinfection and the other by reactivation. Switching reinfection off ($\sigma=0$) lowers the prevalence, which would confound the comparison, so we compensate with reactivation. For $\sigma=0$ and $\theta=5.709$, set A has the same uniform equilibrium as with $\sigma=0.35$ and $\theta=0.05$: the same densities of all classes and the same $\delta$, $p$ and $\varepsilon$. Only the route from latency to disease differs. This value of $\theta$ is far above any realistic one; it serves to isolate the mechanism.

\begin{figure}[!tp]\centering
\includegraphics[width=\textwidth]{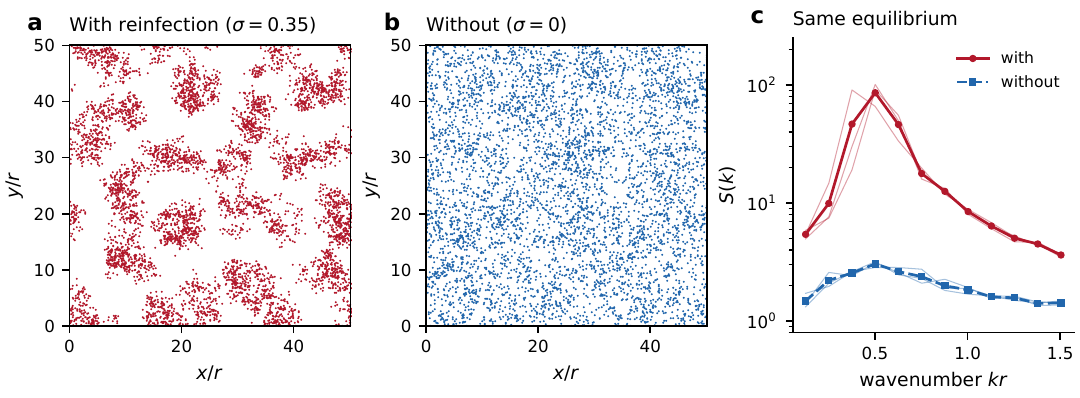}
\caption{Reinfection or reactivation, with the same homogeneous equilibrium ($D_0=D_R=50$, $D_1=0.02$, $D_I=0$). Infectious agents (a) with reinfection, $\sigma=0.35$, $\theta=0.05$, and (b) without, $\sigma=0$, $\theta=5.709$. (c) Structure factor; thin lines: three runs; thick lines: means.}\label{fig:control}
\end{figure}

The two populations are indistinguishable in a well-mixed description, but not in space (Fig.~\ref{fig:control}). With reinfection the infectious agents gather in spots and the peak of the structure factor reaches 86. With reactivation the peak is 3.1 and the persistence of the pattern falls from 0.77 to 0.30. What is left is the response of a slowly damped mode to demographic noise, as expected from its linear growth rate of $-0.02$. Reinfection is coupled to the local number of infectious hosts and reactivation is not, so the two routes are not interchangeable once space matters.

\section{How much second-contact transmission is needed?}\label{sec:ps}

\subsection{Finite mobility and the critical mobility}\label{sec:law}

With finite mobilities naive hosts are depleted around an excess, latent hosts may drift away from it and infectious ones spread it out. The matrix $M(k)$ takes all this into account, and its determinant leads to the following result (proof in \ref{app:proofs}).

\begin{theorem}\label{th:main}
Let $\sigma_R=0$ and let the endemic state be stable against homogeneous perturbations.
\begin{enumerate}
\item[(i)] If $\sigma>0$ and $p<1$, then for every finite $D_1,D_I\ge0$ there is a $D_0^*$ such that the endemic state has a stationary instability at some $k>0$ for all $D_0>D_0^*$.
\item[(ii)] If $\sigma=0$ or $p=1$, then $\det M(k)<0$ for every $k>0$ and all mobilities: no mode crosses zero through a real eigenvalue.
\item[(iii)] If $D_0=D_1=0$, then $\det M(k)<0$ for every $k>0$ and every $D_I$.
\end{enumerate}
\end{theorem}

Reinfection of latent hosts thus makes the endemic state patternable for any values of the other parameters, provided that healthy hosts are fast enough, and nothing else in this version of the model does: neither primary progression alone, as in the SIR model ($p=1$), nor latency with reactivation but no reinfection ($\sigma=0$). Part (iii) covers the opposite assignment, in which only infectious hosts move. Part (i) also holds with $\sigma_R>0$ (Supplementary Section~S8). The theorem does not cover oscillatory instabilities. In a random sample of 3000 parameter sets with stable uniform states and random mobilities, 254 had a stationary instability and 2 an oscillatory one; in 1500 samples each of $\sigma=0$, $p=1$ and $D_0=D_1=0$ we found none of either type.

\begin{figure}[!tp]\centering
\includegraphics[width=.8\textwidth]{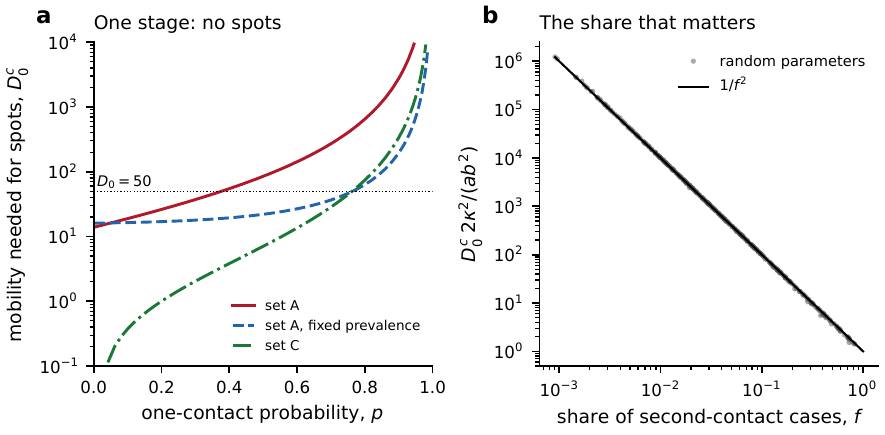}
\caption{Why two stages. (a) Smallest mobility of healthy hosts with a stationary instability against the probability $p$ that one contact is enough ($D_1=0.02$, $D_I=0$, $D_R=D_0$). In the dashed curve $\delta$ is adjusted so that the homogeneous prevalence is that of set A. (b) Exact threshold for $D_1=D_I=0$, scaled as in Eq.~(\ref{eq:fc}), against the share $f$ of cases due to a second contact.}\label{fig:two}
\end{figure}

How fast must healthy hosts be? For immobile latent and infectious hosts ($D_1=D_I=0$) the condition $\det M>0$ becomes
\begin{equation}\label{eq:cond}
\w(k)\left[1+m-\frac a{a+\kappa+D_0k^2}\right]>1 ,
\end{equation}
which is $\Gamma>1$ with one more term: naive hosts are depleted around the excess and are replaced more slowly at large wavelengths. For the disc, with $\w\simeq1-k^2/8$ and small $m$, maximising over $k$ gives (\ref{app:proofs})
\begin{equation}\label{eq:law}
D_0^c\simeq\frac{a}{2m^2},\qquad k_c\simeq2\sqrt m,\qquad
m=\frac{\sigma\delta(1-p)\,x}{(1+x)(\sigma x+1+\theta)^2},
\end{equation}
and, with $m=\kappa f/b$,
\begin{equation}\label{eq:fc}
D_0^c\simeq\frac{a\,b^2}{2\kappa^2}\,\frac1{f^2} .
\end{equation}
The mobility of healthy hosts needed for spots thus grows as the inverse square of the share of second-contact cases. This is an asymptotic scaling and not a universal law: the prefactor depends on the endemic equilibrium through $a$ and $b$, and on the contact kernel through its coefficient $\ell^2$ (Section~\ref{sec:model}), so $f$ alone does not predict the instability. With that prefactor, the exact thresholds of 400 random parameter sets collapse onto (\ref{eq:fc}) over almost three decades of $f$ (Fig.~\ref{fig:two}b); the ratio between (\ref{eq:law}) and the exact threshold had a median of $1.03$, with 90\% of the values between $1.00$ and $1.09$. For set A with $D_0=50$ the critical share is $f_c=0.58$, against $0.57$ from the exact condition. As $p\to1$, $f$ is proportional to $1-p$, and the required mobility diverges as $(1-p)^{-2}$ (Fig.~\ref{fig:two}a). This happens both at fixed parameters and at fixed prevalence, so it is an effect of the number of stages and not of the amount of infection.

\subsection{Agents follow the linear theory}\label{sec:agents}

\begin{figure}[!tp]\centering
\includegraphics[width=.74\textwidth]{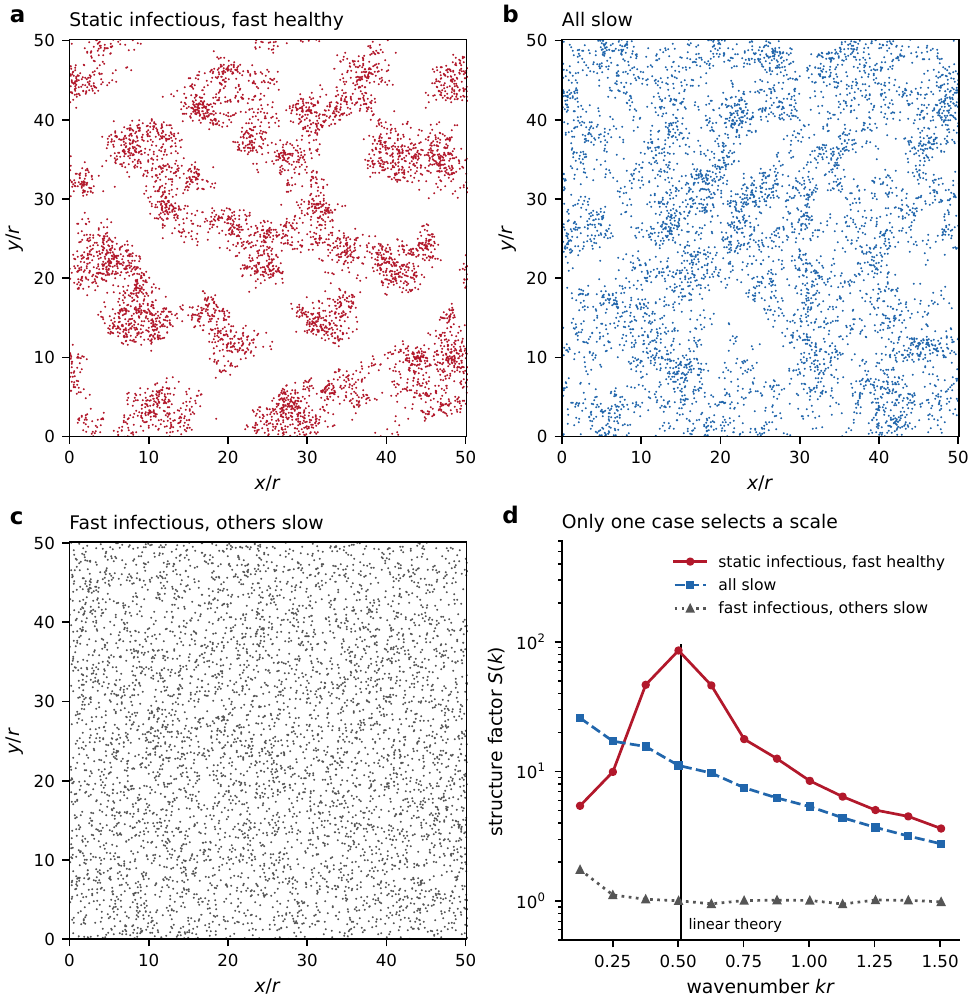}
\caption{State-dependent mobility and patterns (set A). (a--c) Positions of the infectious agents at the end of one run for three assignments of mobility: (a) $D_0=D_R=50$, $D_1=0.02$, $D_I=0$; (b) all $0.02$; (c) $D_I=50$, others $0.02$. (d) Structure factor of the infectious agents, averaged over three runs; one means independent positions. Vertical line: most unstable wavenumber for case (a).}\label{fig:patterns}
\end{figure}

Figure~\ref{fig:patterns} shows set A with three assignments of mobility. With immobile infectious hosts, slow latent hosts ($D_1=0.02$) and fast healthy hosts ($D_0=D_R=50$), infectious agents gather in spots that keep their position for several host lifetimes. The structure factor peaks at a wavelength of $12.5$ radii, the discrete mode of the torus closest to the prediction of $12.4$. If all agents are slow ($D=0.02$) the infection is clustered but has no characteristic length, and the clusters move: the correlation after one lifetime is negative. If only infectious hosts are fast ($D_I=50$), they are distributed almost uniformly, as part (iii) of the theorem predicts. Over 20 combinations of the mobilities of healthy and latent hosts (Supplementary Section~S4) the persistence of the pattern is at least $0.77$ where the theory predicts spots with the time step of the simulations, and at most $0.42$ where it predicts none with any time step. The change is gradual, because demographic noise keeps exciting modes that are only weakly damped \citep{Butler2009,Biancalani2010}.

\subsection{The critical probability of one-contact infection}\label{sec:pT}

Primary progression and reinfection act at different points of the same pathway: $1-p$ is the fraction of new infections that enter the latent class, and $\sigma$ sets how strongly latent hosts respond to new contacts. Can one make up for the other? Let $u=\sigma x/(1+\theta)$ be the ratio between the rate at which latent hosts are reinfected and the rate at which they leave their class by reactivation or death. Then $m$ factorises,
\begin{equation}\label{eq:factor}
m=\frac{\delta}{1+x}\cdot(1-p)\cdot\frac1{1+\theta}\cdot\frac{u}{(1+u)^2},
\end{equation}
and each factor has a meaning: the infections caused by a case, the fraction of them that become latent, the weakening due to reactivation, and the balance between activating latent hosts and exhausting them. Spots exist at mobility $D_0$ if $m\gtrsim\sqrt{a/(2D_0)}$, that is, for $p<p_T$ with
\begin{equation}\label{eq:pT}
1-p_T\simeq\frac{(1+x)(1+\theta)}{\delta}\,\frac{(1+u)^2}{u}\,\sqrt{\frac{a}{2D_0}} .
\end{equation}
The right side is evaluated at the endemic state with $p=p_T$, so the relation is implicit. In 600 random parameter sets the error in $1-p_T$ was below $2.5\%$ for $m<0.05$ and about $5\%$ at most for $m$ up to $0.5$, and $p_T$ is unique when the force of infection is at least as large as the death rate ($x\ge1$), as in sets A and C (Supplementary Section~S3). Note that $p_T$ marks the loss of \emph{linear} instability of the uniform state; patterns of finite amplitude may survive beyond it (Section~\ref{sec:p}).

Two consequences follow. First, $1-p_T$ decreases as $D_0^{-1/2}$: at any finite mobility the stationary instability disappears sufficiently close to the one-stage limit $p=1$, and the whole range $p<1$ is patterned only for infinitely fast healthy hosts. This does not mean that any amount of one-stage transmission destroys the patterns: they exist for appreciable values of $p$, up to $p_T=0.78$ in the examples below. Second, reinfection can compensate for a smaller latent class only up to a point. Since $u/(1+u)^2\le1/4$, with equality at $u=1$,
\begin{equation}\label{eq:comp}
1-p_T\gtrsim\frac{4\,(1+x)(1+\theta)}{\delta}\sqrt{\frac{a}{2D_0}}
\end{equation}
whatever the reinfection efficacy. Below $u=1$ stronger reinfection activates more latent hosts around a spot; above it, it removes them faster than it uses them.

\begin{figure}[!tp]\centering
\includegraphics[width=.9\textwidth]{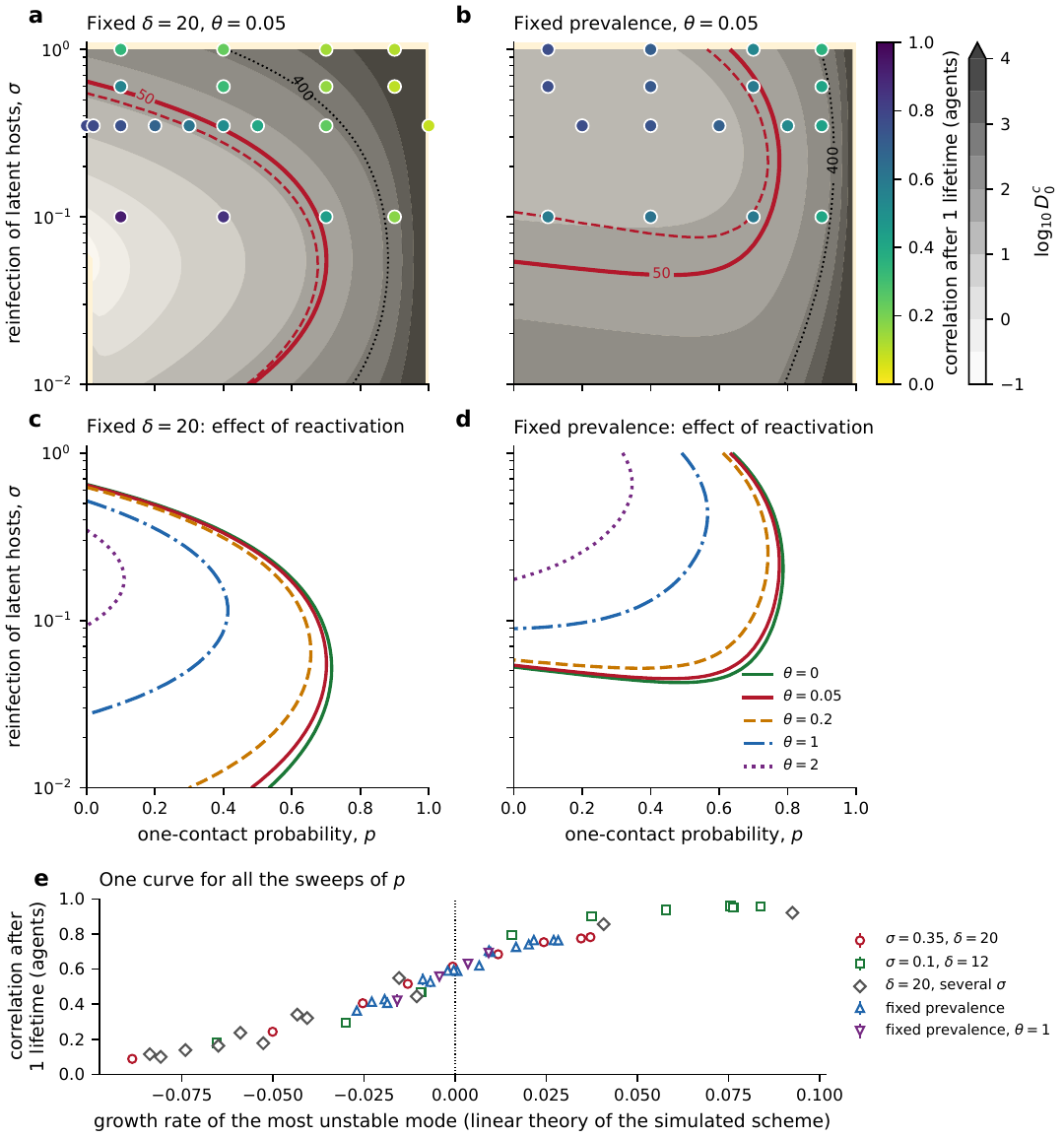}
\caption{Primary progression and reinfection ($\varepsilon=0.04$, $D_1=0.02$, $D_I=0$, $D_R=D_0$). (a, b) Smallest mobility $D_0^c$ of healthy hosts with a stationary instability for $\theta=0.05$, (a) with $\delta=20$ and (b) with $\delta$ adjusted so that $\is=0.0311$. With $D_0=50$ there are spots to the left of the red line. Circles: correlation $C(1)$ of the pattern in the agent-based model with $D_0=50$ (means of six runs). Plain background: no endemic state. (c, d) Boundary for $D_0=50$ and several values of $\theta$, with (c) fixed $\delta$ and (d) fixed prevalence. (e) The same correlation, $C(1)$, against the largest linear growth rate of the simulated scheme in all the simulations with variable $p$ started from the endemic state; bars: standard deviation of six runs. Dashed red lines in (a, b): boundary for $D_0=50$ with the time step of the simulations.}\label{fig:ps}
\end{figure}

Figure~\ref{fig:ps} shows the threshold in the plane of $p$ and $\sigma$, with the other parameters of set A. At fixed $\delta$ and $D_0=50$, $p_T$ reaches $0.70$ at $\sigma\simeq0.05$ and then falls, to vanish at $\sigma\simeq0.6$ (Fig.~\ref{fig:ps}a), partly because a larger $\sigma$ also raises the force of infection. With $\delta$ adjusted to keep the uniform prevalence fixed (Fig.~\ref{fig:ps}b), $p_T$ rises to a broad maximum of $0.78$ at $\sigma\simeq0.2$ and decreases only slowly, to $0.63$ at $\sigma=1$. Once reinfection is strong enough, what decides is the fraction of hosts that enter latency: spots need more than about one fifth of them.

Reactivation weakens the second stage. It shrinks the region of spots without changing its shape (Fig.~\ref{fig:ps}c,d): the largest $p_T$ at fixed prevalence falls from $0.79$ for $\theta=0$ to $0.57$ for $\theta=1$ and $0.35$ for $\theta=2$. The optimal reinfection grows at the same time, from $\sigma\simeq0.2$ to $0.65$, because reinfection has to compete with a faster alternative exit, but it offsets only part of the effect: the factor $1/(1+\theta)$ in (\ref{eq:factor}) remains. In the whole plane of $\sigma$ and $\theta$ (Supplementary Section~S5), at fixed prevalence spots form above a single threshold $\sigma_c(\theta)$, which for $D_0=50$ is between $0.05$ and $0.06$ for $\theta\le0.2$ and rises to $0.51$ at $\theta=3$. At fixed $\delta$, instead, spots also disappear at strong reinfection, an effect of the change of equilibrium and not of the mechanism.

The agent-based model confirms this picture. Over 51 combinations of $p$, $\sigma$, $\theta$ and $\delta$, with six runs each, the linear growth rate of the simulated scheme orders the correlation $C(1)$ of the pattern almost perfectly (Fig.~\ref{fig:ps}e; Spearman rank correlation $0.99$): $C(1)$ is at least $0.62$ at all points with a growth rate above $0.001$ and at most $0.56$ at all those below $-0.003$.

\section{From two-stage to one-stage contagion: nonlinear spatial transitions}\label{sec:p}

\begin{figure}[!tp]\centering
\includegraphics[width=.9\textwidth]{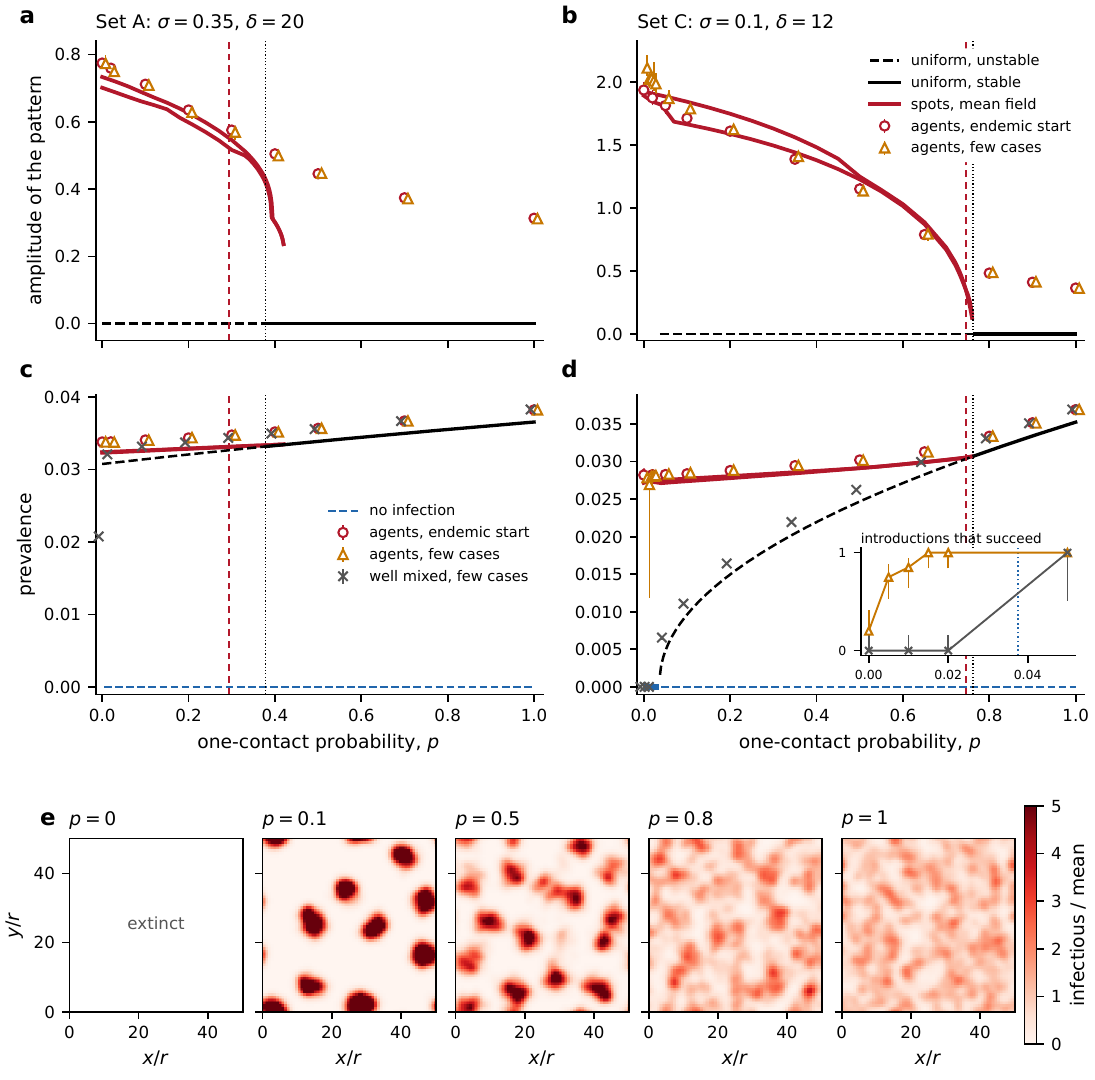}
\caption{Bifurcation diagram in the probability $p$ that one contact is enough ($\theta=0.05$, $\varepsilon=0.04$, $D_0=D_R=50$, $D_1=0.02$, $D_I=0$). (a, b) Amplitude of the pattern and (c, d) prevalence. Black: homogeneous endemic state, stable (solid) or unstable (dashed) against spots. Red lines: patterned states of the mean-field equations, from two initial patterns. Blue: infection-free state of the well-mixed model, stable (thick) or unstable (dashed). Symbols: agent-based model, mean and range of the runs in which the infection became established (six per point, 20 for the introductions with $p\le0.05$ in set C, two to four in the well-mixed control where it invades). Vertical lines: $p_T$ (dotted) and its value for the time step of the simulations (dashed). Inset of (d): share of introductions of a few cases that succeed, with 95\% Wilson intervals \citep{Wilson1927}; dotted line: $R_0=1$. Prevalences in the simulations are a few per cent above the theory because of the time step. In set A the homogeneous state also becomes unstable to its own oscillation for $p<0.0125$, hence the lower prevalence of the well-mixed control at $p=0$. (e) Smoothed density of infectious agents 15 lifetimes after the introduction of a few cases in set C; at $p=0$, one of the 16 runs of 20 in which the infection was lost.}\label{fig:bif}
\end{figure}

The linear theory says when the uniform state becomes unstable, not what replaces it. We now fix $\sigma$ and $\theta$ at values that give spots and move $p$ over its whole range, from a contagion in which no contact is enough by itself ($p=0$) to a one-stage epidemic ($p=1$). We use set A and set C, which differ in the strength of reinfection. In the well-mixed model with set A the endemic state exists down to $p=0$; in set C there is none for $p<0.037$. For each $p$ we followed the patterned state of the mean-field equations numerically, with a Fourier method in space and a fourth-order exponential time integrator \citep{Cox2002,Kassam2005} (Supplementary Section~S2), and ran the agent-based model from the endemic state. Figure~\ref{fig:bif} is the resulting bifurcation diagram.

\paragraph{Towards one stage} The uniform state becomes stable at $p_T=0.378$ in set A and $0.763$ in set C (Fig.~\ref{fig:bif}a,b), where $58$\% and $13$\% of the cases come from a second contact. The patterns end in two different ways. In set C the transition is continuous, as in a supercritical bifurcation \citep{Strogatz2018}: the square of the amplitude decreases linearly and extrapolates to zero at $p=0.761$, next to $p_T$. In set A it is discontinuous, as in a subcritical one; we have not derived the amplitude equations near the threshold, so this is a description of the numerical branches and not a proof of the type of bifurcation. The pattern survives beyond $p_T$, up to $p=0.42$, where its amplitude is still $0.24$, and then collapses, so that between $0.378$ and $0.42$ the uniform state and the spots are both stable and the outcome depends on the history. This does not change with the grid, the time step, the integration time or the size of the box; one of the initial patterns was lost earlier, above $p=0.39$ (Supplementary Section~S2). The underlying mechanism thus changes continuously with $p$, but the spatial organization it supports can be lost through different nonlinear transitions.

Beyond $p_T$ the infection is not less common, but more: the prevalence keeps growing with $p$. What is lost is its spatial organization. In the agent-based model the amplitude decreases without a visible jump, because noise excites damped modes \citep{Butler2009,Biancalani2010}, and $C(1)$ falls in set C from $0.96$ at $p=0$ to $0.18$ at $p=1$.

\paragraph{Towards two stages} At the other end the patterns are strongest: the patterned state continues down to $p=0$, where its amplitude is largest. In set C this has a consequence that the well-mixed model cannot show. Below $p=0.037$ there is no uniform endemic state, and yet the spots survive, with a prevalence of $0.028$ (for $p\lesssim0.04$ they can pulsate in time around it). \citet{Chen2019} found the same effect with two cooperating infections. The local accumulation of latent hosts makes second contacts frequent enough within a spot, although they would be too rare if the same cases were spread out. In the simulations with $p=0$ and $0.02$ the infection persisted for 30 lifetimes in all 12 runs that started from many cases and in all 16 that started from a single spot of about 80 cases.

\section{Dynamical consequences: memory, invasion and persistence}\label{sec:outbreaks}

\subsection{Memory of the pattern}

The theorem says that the growing mode does not oscillate, not that the spots of a finite population stay in place. In runs of 50 lifetimes with set A, $C(\tau)$ falls to one half after $4.8$ host lifetimes, more than 100 infectious periods. Individual spots have a median lifetime between $1.5$ and $2.4$ host lifetimes, depending on how they are defined, and hardly move while they exist: the same places stay infected for several lifetimes, and over tens of lifetimes the pattern reorganizes while its characteristic distance is kept (Supplementary Section~S6). The memory time grows from $1.3$ to $12$ lifetimes when $\bar k$ goes from 50 to 400, approximately in proportion to $\bar k$, whereas the pattern of the deterministic equations is almost still. The loss of memory is therefore caused by demographic noise. Reactivation shortens the memory, but when we reduce the growth rate by the same amount in another way the memory is not longer. Within the cases studied, the temporal stability of the patterns thus seems to be set by the strength of the instability and by demographic noise, rather than by a separate renewal of spots through reactivation; we have not shown this in general.

\subsection{Invasion}\label{sec:invasion}

Spots also help the infection to start. In set C we introduced a few cases at random into a naive population 20 times for each small $p$ (inset of Fig.~\ref{fig:bif}d). The infection became established in 4 of 20 introductions with $p=0$, 15 with $p=0.005$, 17 with $p=0.01$, and in all of them from $p=0.015$ on, although $R_0<1$ up to $p=0.0375$. In the well-mixed control none of the 60 introductions with $p\le0.02$ succeeded. Infectious hosts that stay in place surround themselves with latent ones, and some of these groups grow into spots. This lower limit depends on chance and on the number of cases introduced, so it is not a bifurcation point. An infection introduced in set C thus has three regimes (Fig.~\ref{fig:bif}e): probable extinction when practically no contact is enough by itself, spots over a wide intermediate range, and a uniform endemic state near one-stage contagion. In set A, with stronger reinfection, the first regime is absent.

\subsection{Spots replace outbreaks}

\begin{figure}[!tp]\centering
\includegraphics[width=.8\textwidth]{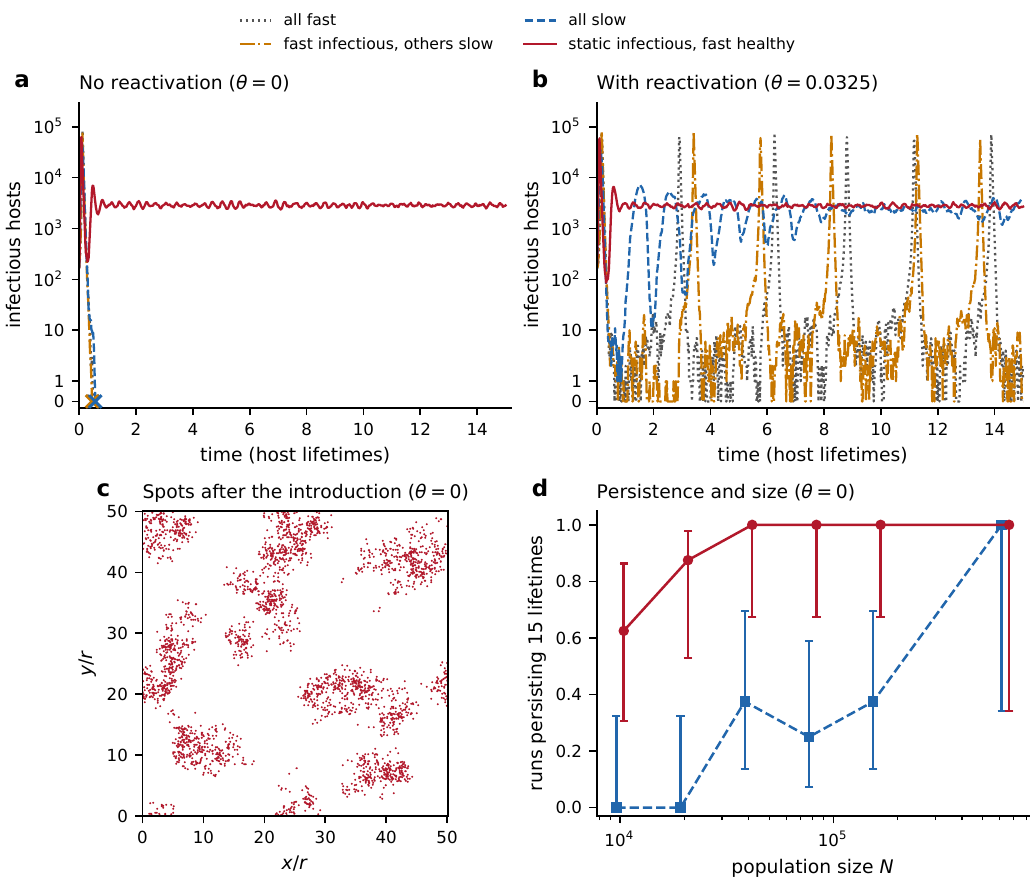}
\caption{Spots replace outbreaks (set B, $\varepsilon=0.02$). Number of infectious agents after the introduction of the infection in a naive population of $1.6\times10^5$ agents, one run per case, (a) without and (b) with reactivation; crosses: extinction. (c) Infectious agents at the end of the run with immobile infectious hosts in (a). (d) Share of runs in which the infection persists for 15 lifetimes without reactivation, against population size at constant density; bars: 95\% Wilson intervals \citep{Wilson1927} (8 runs per size up to $1.6\times10^5$, 2 at $6.4\times10^5$).}\label{fig:outbreaks}
\end{figure}

In set B the uniform endemic state is unstable and the well-mixed model has outbreak cycles. With $D_0=100$, $D_1=0.02$ and $D_I=0$ the most unstable spatial mode grows faster (rate $0.036$) than the uniform oscillation ($0.028$). We introduced one infectious host per thousand in a naive population with four assignments of mobility (Fig.~\ref{fig:outbreaks}). Without reactivation, the first outbreak is followed by extinction in every run in which all agents or only the infectious ones are fast. With immobile infectious hosts it leaves spots behind, and prevalence settles near its endemic value: between lifetimes 5 and 15 there were never fewer than 2300 infectious agents in any of eight runs. Populations in which everybody is slow are intermediate: 3 of 8 runs persisted, in clusters that keep moving. With reactivation ($\theta=0.0325$) no run ended in permanent extinction, but with fast infectious hosts there are large outbreaks separated by silences in which the number of infectious agents repeatedly falls to zero, whereas with immobile ones prevalence is almost constant.

This protection has a limit. With immobile infectious hosts the infection persisted in 5 of 8 runs with $N=10^4$, 7 of 8 with $2\times10^4$ and in all runs with $N\ge4\times10^4$ (Fig.~\ref{fig:outbreaks}d). At constant density the side of the system is $12.5$ radii for $N=10^4$, less than one wavelength of the pattern ($18.8$ radii): the infection is at risk when the system is smaller than the spacing of the spots. In the well-mixed model without reactivation, whose silences have troughs of $10^{-10}$ of the population \citep{MunozTB}, populations of the order of $10^{10}$ would be needed. Spots and reactivation are therefore two different routes to persistence, and each can fail where the other works (Supplementary Section~S11): reactivation when it is slow compared with the length of the silence, and spots when the system is too small.

\section{Assumptions and scope}\label{sec:robust}

The Supplementary Material (Sections~S7--S10) tests four assumptions. (i) If hosts have a fixed number of contacts regardless of local density, spots still form, but they need faster healthy hosts ($D_0=38$ instead of $16$ for set A) and reinfection must be strong enough. (ii) Immunity after recovery is the most sensitive assumption: spots survive if recovered hosts have a few per cent of the susceptibility of naive ones, and are lost at about 5--10\% of it. (iii) Infectious hosts need not be immobile. If they move with $D_I>0$, the threshold becomes approximately $(1+8D_I)$ times its value for $D_I=0$; for set A they must travel about 11 times less far than healthy ones in the same time, and for $\sigma=0.1$ only 2.4 times less far. (iv) If illness also reduces the transmission rate, spots form more easily as long as the endemic state exists, because the force of infection decreases.

The model is a minimal model of contact-history-dependent activation and not a representation of any particular infection. It leaves out diagnosis and treatment, the heterogeneity of hosts, the structure of contacts and disease-induced mortality, and we have not calibrated it, because a partial calibration would suggest a predictive power that it does not have. What we claim are relations between mechanisms. Proximity stands for the opportunity of transmission. For tuberculosis, which motivated the model, three remarks bound its use. Most transmission in high-burden settings occurs outside the household, between people who are not regular contacts \citep{McCreesh2018}, so casual contacts with whoever passes by are not an unreasonable starting point; the spots are structures of the model, however, and not predictions of the observed clusters of tuberculosis \citep{Shaweno2018}, which may have many other causes; and reactivation at a constant rate is a simplification, since the risk of disease is highest soon after infection and then declines \citep{Behr2018}, part of that early risk being included in $p$.

\section{Discussion}

The results suggest a general reading, which we offer as an interpretation and not as a theorem: the exposure history of the hosts can act as an effective spatial variable, even when the elementary rules of contact are linear. In our model each infectious contact acts at a constant rate, and no single transition is nonlinear in the number of infectious neighbours. The nonlinearity appears only when the history is counted: a host that has already been exposed responds differently to the next exposure, and because that history stays where the exposure happened, the response becomes local. This connects the model with complex contagion, in which adoption requires exposure to several sources \citep{Centola2007}, and with generalized contagion models in which the effect of a contact depends on the memory of earlier ones \citep{Dodds2004,Janssen2004}. In those models the memory usually enters through a threshold or an accumulated dose \citep{Dodds2005,Hoffmann2019}. Here it is carried by a class of mobile agents with an internal state, as in interacting-particle systems with history-dependent transitions, and the spatial distribution of that exposure history can itself become a mechanism of pattern formation. In our main model the history is held by the latent class; with imperfect immunity, slowly moving recovered hosts that can be reinfected can hold it instead (Supplementary Section~S8). Other nonlinearities, such as saturated incidence, can also produce patterns \citep{Sun2012}; what the theorem says is that, when none of them is present, latency alone does not provide one.

The comparison at equal equilibrium is the clearest test of the mechanism, and it carries two further messages. First, reinfection and reactivation move a host between the same two classes, but they are not interchangeable once space matters, so the spatial distribution of cases carries information on the route to disease that prevalence does not. Whether this can be used with data is an open question, because heterogeneity in contacts, housing or susceptibility also produces clusters. Second, the same increase of $\sigma$ removes the spots at fixed $\delta$ and creates them at fixed prevalence, so a sensitivity analysis that varied one rate at a time would blame reinfection for what the change of the equilibrium does.

The spatial organization changes the dynamics of the infection. In the well-mixed two-stage model, small $p$ brings bistability: the infection can persist but cannot invade \citep{Katriel2019}. Space changes both sides of this picture. As with two cooperating infections \citep{Chen2019}, spots can persist where the well-mixed endemic state does not exist, and they can grow from a few cases where $R_0<1$, although this becomes unlikely when $p$ is practically zero. Spots also replace the outbreaks and silences of the well-mixed model, because naive hosts arrive from everywhere and a spot never has to wait for the local population to be renewed.

One consequence needs a careful reading. In the model, immobilising infectious hosts can make endemic an infection that would otherwise have died out, even if they transmit at 60\% of their original rate. This is \emph{not} an argument against isolation, which takes infectious hosts out of the flow of healthy ones and reduces transmission below the value at which the endemic state disappears. The result concerns reduced movement with insufficient reduction of contact, as when patients remain untreated in crowded places that others visit.

\paragraph{Limitations} Brownian motion over a lifetime is not human mobility, and newborns appear at random positions, which by itself mixes the population. We neglected disease-induced mortality, which would make the density variable. The theorem excludes stationary instabilities only. Spots need a strong contrast of mobility for some parameters, set A among them, and are fragile against the reinfection of recovered hosts. Most points of the simulations have two to eight runs, so the boundaries in finite populations are approximate, and the torus holds only about ten to twenty spots, which limits the patterns that fit and may shift the end of the hysteresis interval. The memory times span many host lifetimes, during which no real population would keep its parameters constant; they measure how firmly a spot is held and are not a forecast. Finally, the theory is a large-$\bar k$ limit and loses accuracy for very contagious infections.

\section{Conclusions}

Two-stage contagion does more than modify epidemic thresholds or temporal dynamics. By coupling the memory of a previous exposure to local reinfection, it can change the spatial organization of contagion, generating persistent patterns that are absent from the corresponding one-stage process. This does not mean that one-stage contagion can never form patterns: other nonlinear incidence mechanisms can, but they are not present here. In a model with local contacts, state-dependent mobility, a constant rate for every contact and full immunity after recovery, the second contact is necessary for a stationary instability of the endemic state and, with fast enough healthy hosts, sufficient. The share of second-contact cases, together with the endemic equilibrium that fixes the prefactor, sets the mobility contrast required; it is not by itself a complete predictor of the instability. As the probability $p$ that one contact is enough increases, the instability disappears at a value $p_T<1$, for which we give a closed relation, and the patterns end continuously or with hysteresis. As $p$ decreases they persist down to $p=0$, even where a well-mixed population could not sustain the infection. In finite populations the patterns are long-lived but not fixed, help the infection to invade, and replace the outbreaks and silences of the well-mixed model, provided that recovery protects well and that the system is not small compared with their spacing.

\section*{Data availability}
The C source of the model, the scripts that run the simulations, reduce their output and draw every figure, the linear stability code, the reduced data behind each figure and one row per run with its observables are openly available in Zenodo at \href{https://doi.org/10.5281/zenodo.25502800}{doi:10.5281/zenodo.25502800}. The Supplementary Material, appended to this preprint, contains the numerical checks and the secondary analyses.

\section*{Funding}
This research did not receive any specific grant from funding agencies in the public, commercial, or not-for-profit sectors.

\section*{CRediT authorship contribution statement}
Both authors contributed equally to this work. \textbf{Francisco J. Mu\~noz} and \textbf{Juan Carlos Nu\~no:} Conceptualization, Methodology, Software, Formal analysis, Investigation, Visualization, Writing -- original draft, Writing -- review \& editing.

\section*{Declaration of competing interest}
The authors declare that they have no known competing financial interests or personal relationships that could have appeared to influence the work reported in this paper.

\section*{Declaration of generative AI and AI-assisted technologies in the writing process}
During the preparation of this work the authors used Claude (Anthropic) in order to develop and check the mathematical arguments, write and run the simulation and analysis code, search the literature and draft the text. After using this tool, the authors reviewed and edited the content as needed and take full responsibility for the content of the published article.

\appendix
\section{Linear stability: statements and proofs}\label{app:proofs}

For $\sigma_R=0$ recovered hosts do not act on the other classes, and the growth rates of perturbations proportional to $e^{\Lambda t+i\mathbf k\cdot\mathbf x}$ are the eigenvalues of
\begin{equation}\label{eq:M}
\scalebox{0.85}{$M(k)=\begin{pmatrix}
-(a+\kappa+D_0k^2)&0&-\delta\w\so\\
(1-p)a&-(\sigma a+\kappa(1+\theta)+D_1k^2)&\delta\w[(1-p)\so-\sigma\sone]\\
pa&\sigma a+\kappa\theta&\delta\w[p\so+\sigma\sone]-1-D_Ik^2
\end{pmatrix}$}.
\end{equation}

\begin{lemma}\label{lem:id}
At the endemic state, $\delta\so\,[\,pb+(1-p)(\sigma a+\kappa\theta)\,]=b$. In particular $\delta p\so\le1$.
\end{lemma}
\begin{proof}
The equation for $s_1$ gives $b\sone=(1-p)a\so$, and the equation for $i$ gives $pa\so+(\sigma a+\kappa\theta)\sone=\is=a/\delta$. Eliminate $\sone$ and divide by $a$. The second claim follows because the term with $(1-p)$ is non-negative.
\end{proof}

\begin{proposition}\label{prop:det}
With $A=a+\kappa+D_0k^2$, $B=b+D_1k^2$, $C=1+D_Ik^2$ and $G=b+\delta p\so D_1k^2$,
\begin{equation}\label{eq:det}
\det M(k)=\w(k)\left[(A-a)\,G+A\,\sigma\delta\sone(\kappa+D_1k^2)\right]-ABC .
\end{equation}
If $\det M(k)>0$, $M(k)$ has a positive real eigenvalue: the endemic state is unstable to a stationary perturbation of wavenumber $k$. If $\det M(k)<0$, the number of positive real eigenvalues is even.
\end{proposition}
\begin{proof}
Let $H=\sigma a+\kappa\theta$, so $B-H=\kappa+D_1k^2$. Expanding along the first row,
\begin{multline*}
\det M=A\left\{\delta\w\,\so[(1-p)H+pB]+\delta\w\,\sigma\sone(B-H)-BC\right\}\\
-\delta\w\so a\,[(1-p)H+pB].
\end{multline*}
By Lemma~\ref{lem:id}, $\delta\so[(1-p)H+pB]=b+\delta p\so D_1k^2=G$, and (\ref{eq:det}) follows. The determinant is the product of three eigenvalues, the complex ones in conjugate pairs; its sign fixes the parity of the number of positive real ones.
\end{proof}

Equation~(\ref{eq:id}) is the first statement of the lemma divided by $b$.

\begin{proof}[Proof of Theorem~\ref{th:main}]
(i) Divide (\ref{eq:det}) by $A$ and let $D_0\to\infty$ at fixed $k>0$. Then $(A-a)/A\to1$ and the condition $\det M>0$ becomes $\w\,[G+\sigma\delta\sone(\kappa+D_1k^2)]>BC$. As $k\to0$ the left side tends to $b(1+m)$ and the right side to $b$. Since $\sigma>0$ and $p<1$ imply $\sone>0$ and $m>0$, the inequality holds at some small $k>0$, and by continuity it holds at that $k$ for all large enough $D_0$.

(ii) In both cases $\sigma\sone=0$. By Lemma~\ref{lem:id}, $G\le B$. Since $A-a<A$, $C\ge1$ and $\w\le1$, $\w(A-a)G<ABC$.

(iii) Now $A=a+\kappa$, $B=G=b$ and (\ref{eq:det}) is positive only if $\w\,[\kappa+(a+\kappa)m]>(a+\kappa)C$. Homogeneous stability requires $\det M(0)<0$, that is, $\kappa+(a+\kappa)m<a+\kappa$. As $\w\le1\le C$, the condition cannot hold.
\end{proof}

The following corollary gives the critical probability $p_T$.

\begin{corollary}\label{cor:f}
Let $\sigma_R=0$. If
\begin{equation}\label{eq:fmin}
f<f_{\min}=\inf_{k>0,\ \w(k)>0}\left[\frac1{\w(k)}-1+\frac{a}{a+\kappa+D_0k^2}\right],
\end{equation}
then $\det M(k)<0$ for every $k>0$, whatever $D_1,D_I\ge0$. Hence, for fixed $\delta>1$, $\sigma$, $\theta$, $\varepsilon$ and $D_0$, there is a $p_T<1$ such that no stationary instability exists for $p_T<p\le1$.
\end{corollary}
\begin{proof}
If $\w\le0$, (\ref{eq:det}) is negative. If $\w>0$, divide (\ref{eq:det}) by $ABC$. Since $G\le B$, $\kappa+D_1k^2\le B$ and $C\ge1$, $\det M/(ABC)\le\w\,[\,1-a/A+f\,]-1$, which is negative for every $k$ if (\ref{eq:fmin}) holds. As $k\to0$ the bracket in (\ref{eq:fmin}) tends to $a/(a+\kappa)>0$, as $k$ approaches a zero of $\w$ or infinity it diverges, and in between it is positive, so $f_{\min}>0$. When $p\to1$, $a\to\kappa(\delta-1)>0$ and $f_{\min}$ tends to a positive limit, whereas $\sone$ and $f$ vanish as $1-p$.
\end{proof}

\paragraph{Threshold mobility} For $D_1=D_I=0$, Eq.~(\ref{eq:det}) divided by $ABC$ gives condition (\ref{eq:cond}). For the disc, with $\w\simeq1-k^2/8$, maximising the left side over $k$ gives
\begin{equation}\label{eq:D0c}
D_0^{c}\simeq\frac{(a+\kappa)^2}{8\left[\sqrt a-\sqrt{a-m(a+\kappa)}\right]^2},\qquad
k_c^2\simeq\frac{\sqrt{8aD_0^c}-(a+\kappa)}{D_0^c}.
\end{equation}
For set A this gives $D_0^c\simeq14.8$, against $15.5$ from (\ref{eq:det}) with the exact kernel. Expanding (\ref{eq:D0c}) for small $m$ gives (\ref{eq:law}).

\clearpage


\section*{Supplementary material}

# Supplementary Material

Spatial self-organization induced by two-stage contagion


Francisco J. Muñoz, Juan Carlos Nuño


Numbers of sections, equations and figures without the letter S refer to the main text.

## S1 Linear theory of the simulated scheme

Let $u = (s_0, s_1, i, r)$ be the mean densities and $h = \Delta t$. In one step every agent feels the exposure rate $\lambda = \delta\, w * i$ of the beginning of the step, makes at most one transition with competing exponential risks, and then diffuses. In the limit of many agents this is the map $u \mapsto \mathcal{D}_h\, \mathcal{R}_h(u, \lambda)$, where, with $h_0 = \lambda + \kappa$ and $h_1 = \sigma\lambda + \kappa(1 + \theta)$,

$$
\begin{aligned}
\mathcal{R}_h : \quad s_0 &\mapsto s_0 e^{-h_0 h} + b, & \qquad s_1 &\mapsto s_1 e^{-h_1 h} + (1 - p)\tfrac{\lambda}{h_0} F_0, \\
i &\mapsto i\, e^{-h} + p\tfrac{\lambda}{h_0} F_0 + \tfrac{\sigma\lambda + \kappa\theta}{h_1} F_1, & \qquad r &\mapsto r\, e^{-\kappa h} + (1 - \kappa)(1 - e^{-h})\, i,
\end{aligned}
$$

$F_0 = s_0(1 - e^{-h_0 h})$, $F_1 = s_1(1 - e^{-h_1 h})$, $b$ is the spatial mean of all deaths in the step, and $\mathcal{D}_h$ multiplies the mode $k$ of class $j$ by $e^{-D_j k^2 h}$. We computed the homogeneous fixed point of the map numerically, linearised it at each $k$ (the total of the newborns does not change for $k > 0$) and defined the growth rate as $\ln|\Lambda(k)|/h$, with $\Lambda$ the eigenvalue of largest modulus. It tends to the growth rate of Section 3 as $h \to 0$. Table S1 shows the size of the effect. The threshold $p_T$ is displaced much more in set A than in set C because in set A the growth rate changes slowly with $p$.

Table S1: Effect of the time step on the linear threshold ($D_0 = D_R = 50$, $D_1 = 0.02$, $D_I = 0$).

| | $\Delta t = 0.1$ | 0.05 | 0.025 | 0 |
| --- | --- | --- | --- | --- |
| $p_T$, set A | 0.294 | 0.348 | 0.366 | 0.378 |
| $p_T$, set C | 0.747 | 0.757 | 0.761 | 0.763 |
| growth rate of set A, $p = 0.2$ | 0.0118 | 0.0185 | 0.0210 | 0.0229 |
| growth rate of set A, $p = 0.3$ | −0.0007 | 0.0060 | 0.0083 | 0.0100 |
| growth rate of set A, $p = 0.4$ | −0.0130 | −0.0065 | −0.0043 | −0.0029 |

Table S2 shows that in the simulations the effect is small. The displacement of the threshold is hidden by the noise, which keeps the correlation around 0.5 to 0.6 on both sides of it. At a point with a large $\delta$, where theory and simulations agree less well, the number of agents per contact area matters more than the time step.

## S2 Patterned states of the mean-field equations

The patterned states of Fig. 6 were obtained by integrating Eq. (2) with $\sigma_R = 0$, without the recovered class, which does not act on the others. Space is treated with a Fourier method with dealiasing, on a periodic square of side $L = 50.1\, r$ with $48 \times 48$ points, and time with the fourth-order exponential time-differencing Runge–Kutta scheme (ETDRK4) of Cox and Matthews [1], in the form of Kassam and Trefethen [2], with step 0.4. The products are dealiased by discarding the modes whose wavenumber exceeds two thirds of the largest one. For the parameters of set A

Table S2: Correlation of the pattern after one lifetime in the agent-based model with several time steps ($\bar{k} = 200$ unless stated). Last row: $\delta = 51.7$.

| | $\Delta t = 0.1$ | 0.05 | 0.025 |
|---|---|---|---|
| set A, $p = 0.2$ | 0.68 | 0.69 | 0.68 |
| set A, $p = 0.3$ | 0.61 | 0.62 | 0.61 |
| set A, $p = 0.4$ | 0.52 | 0.54 | 0.54 |
| $\sigma = 0.1$, $p = 0.1$, $i^* = 0.0311$ | 0.59 (0.80 with $\bar{k} = 800$) | – | 0.62 |

at $p = 0.3$ the solution after three lifetimes changes by less than $2 \times 10^{-3}$ (relative) in amplitude if the step is divided by four. A pattern grown from noise was followed in small steps of $p$ upwards, until it disappeared, and downwards, to $p = 0$.

Table S3 repeats the end of the branch with other resolutions, time steps, integration times, initial conditions and sizes of the box. In all the cases the pattern survives beyond $p_T = 0.378$ (Fig. S1a). In ten of the eleven it does so up to $p = 0.42$, is lost at 0.425 and has the same final amplitude to within 4%. In the other one, with a different initial pattern, it is lost already at 0.395, so the width of the hysteresis depends on the arrangement of the spots. In the two cases tested (reference and box 1.5), the uniform state with 1% noise returns to uniformity for $p \geq 0.38$ and develops spots for $p \leq 0.375$, so both states are stable in between. The cases differ below $p \simeq 0.39$, where several arrangements of spots coexist. In set C (Fig. S1b) the squared amplitude decreases linearly and vanishes at $p = 0.761$, next to $p_T = 0.763$, as in a supercritical bifurcation. The branches of the main text use $72 \times 72$ points and step 0.4 for set A, and $96 \times 96$ points and step 0.2 for set C, whose spots are narrower; with $144 \times 144$ points the prevalence of set C at $p = 0$ and 0.04 changes by about 0.1%.

Table S3: Patterned state of set A near its end. Box: side relative to $50.1\,r$. The last column is the largest $p$, in steps of 0.005, at which the pattern survives; $p_T = 0.378$.

| case | grid | box | step | lifetimes per $p$ | amplitude, $p = 0.36$ | $p = 0.40$ | survives up to |
|---|---|---|---|---|---|---|---|
| reference | $48^2$ | 1 | 0.4 | 300 | 0.459 | 0.301 | 0.42 |
| time step / 4 | $48^2$ | 1 | 0.1 | 300 | 0.459 | 0.301 | 0.42 |
| grid 72 | $72^2$ | 1 | 0.4 | 300 | 0.460 | 0.301 | 0.42 |
| 3 times longer | $48^2$ | 1 | 0.4 | 900 | 0.460 | 0.301 | 0.42 |
| other seed 1 | $48^2$ | 1 | 0.4 | 300 | 0.469 | – | 0.39 |
| other seed 2 | $48^2$ | 1 | 0.4 | 300 | 0.360 | 0.301 | 0.42 |
| other seed 3 | $48^2$ | 1 | 0.4 | 300 | 0.459 | 0.301 | 0.42 |
| box 1.25 | $60^2$ | 1.25 | 0.4 | 300 | 0.362 | 0.303 | 0.42 |
| box 1.5 | $72^2$ | 1.5 | 0.4 | 300 | 0.398 | 0.299 | 0.42 |
| box 1.5, seed 1 | $72^2$ | 1.5 | 0.4 | 300 | 0.462 | 0.304 | 0.42 |
| box 2 | $96^2$ | 2 | 0.4 | 300 | 0.455 | 0.304 | 0.42 |

# S3 Accuracy and uniqueness of the relation for $p_T$

Equation (11) follows from $m^2 = a/(2D_0)$, the limit for small $m$ of Eq. (A.4) with $\hat{w} \simeq 1 - k^2/8$, and from the factorisation (10), which is exact. It assumes $D_1 = D_I = 0$, $D_R = D_0$, full immunity and a homogeneous state that is stable against homogeneous perturbations.

We compared it with the exact loss of the instability, computed from Eq. (A.2), in 600 random parameter sets with a threshold in $p$: $\delta$ between 1.5 and 60, $\sigma$ between 0.01 and 1 and $\varepsilon$ between 0.005 and 0.2 (all log-uniform), $\theta = 0$ or uniform between 0 and 3, and $D_0$ log-uniform between 3 and $10^4$. Table S4 shows the error in $1 - p_T$. It is controlled by $m$ and does not grow near the edge of the endemic region as such. The last change of sign was used when there were two.

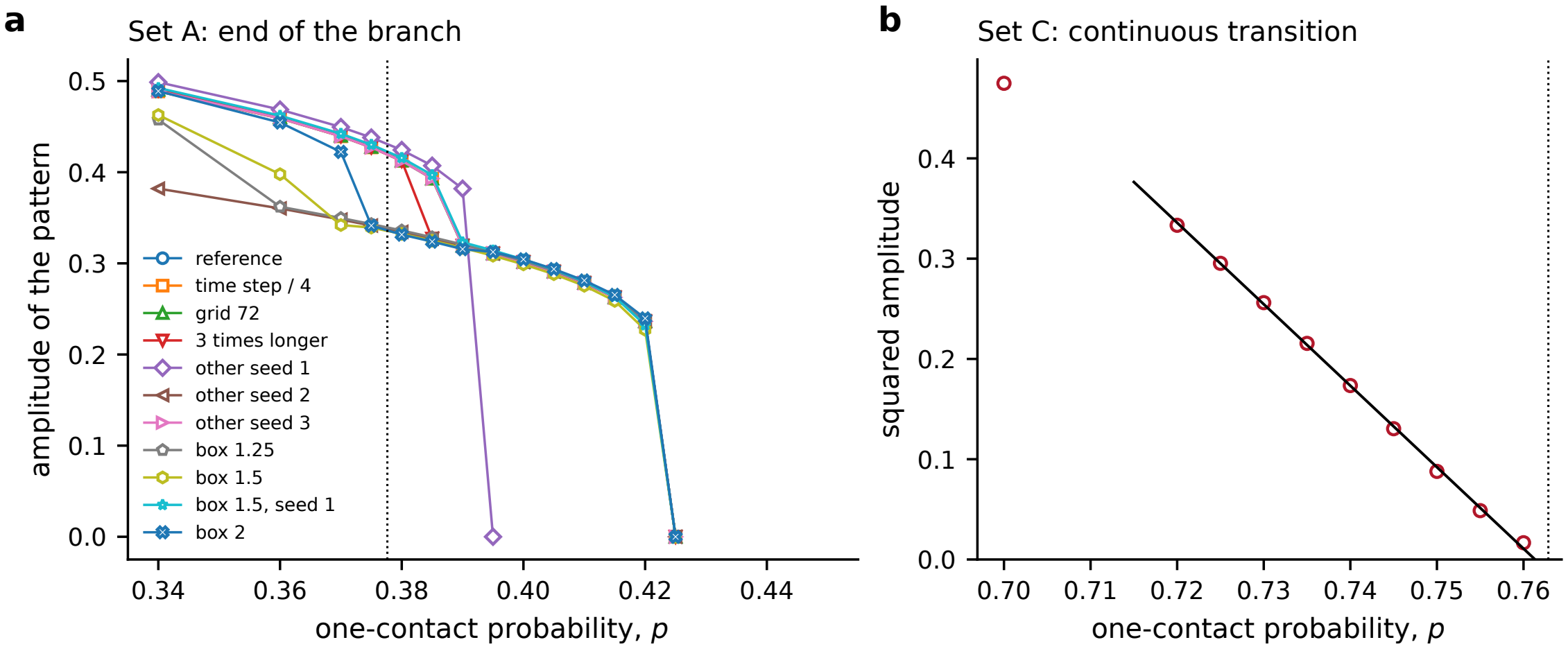


Figure S1: End of the patterned states. (a) Set A, all the cases of Table S3. (b) Set C: squared amplitude and linear fit for $p \geq 0.73$. Dotted lines: $p_T$.

Table S4: Relative error of Eq. (11) in $1 - p_T$, by the value of $m$ at the threshold.

| $m$ | sets | median | 95th percentile | maximum |
| --- | --- | --- | --- | --- |
| below 0.02 | 318 | 0.1% | 0.7% | 2.2% |
| 0.02 to 0.05 | 165 | 0.4% | 1.0% | 2.5% |
| 0.05 to 0.1 | 77 | 0.8% | 1.8% | 2.1% |
| 0.1 to 0.2 | 31 | 1.9% | 3.3% | 4.0% |
| 0.2 to 0.5 | 9 | 3.8% | 5.0% | 5.2% |

For the uniqueness, at this order the condition for the instability is $F(p) = 2D_0m^2/a > 1$. With $m$ from (8) and $a = \kappa x$, $F \propto (1-p)^2 x\,(1+x)^{-2}(\sigma x + 1 + \theta)^{-4}$ and

$$\frac{d \ln F}{dp} = -\frac{2}{1-p} + \frac{dx}{dp}\left[\frac{1}{x} - \frac{2}{1+x} - \frac{4\sigma}{\sigma x + 1 + \theta}\right]. \tag{S1}$$

The equation for $x$ depends on $p$ only through $R_0$, and on the upper branch $dx/dp > 0$. For $x \geq 1$ one has $1/x \leq 2/(1+x)$, so the bracket is negative and $F$ is strictly decreasing: there are spots for $p < p_T$ and none above. If $x < 1$ at small $p$, $F$ can first increase. In the random sample the exact condition changed sign once in 563 cases and twice in 37, all of them among the 252 sets with $x < 1$ at the smallest $p$ with an endemic state. At fixed prevalence or fixed $\delta$, in 158 cases around set A with $0 \leq \theta \leq 2$, $0.05 \leq \sigma \leq 1$ and $50 \leq D_0 \leq 1000$, the error in $1 - p_T$ is at most 1.1%.

# S4 Mobility of healthy and of latent hosts

We varied the mobility of healthy and of latent hosts, with immobile infectious hosts, at 20 points with three runs each (Fig. S2). The persistence of the pattern changes across the theoretical boundary: averaged over runs, it is at least 0.77 at the six points where the theory predicts spots with the time step of the simulations, and at most 0.42 at the eleven points where it predicts none with any time step. The three points that lie between the two boundaries have intermediate values, from 0.56 to 0.60. The change is gradual, because demographic noise keeps exciting modes that are only weakly damped. The more mobile latent hosts are, the faster healthy hosts must be: for $D_0 = 50$ spots survive $D_1 = 2$ but not $D_1 = 8$. Above threshold the most unstable wavelength grows slowly with $D_0$: for set A with $D_1 = 0.02$ it is 12.4, 14.8 and 17.8 contact radii for $D_0 = 50$, 100 and 200.

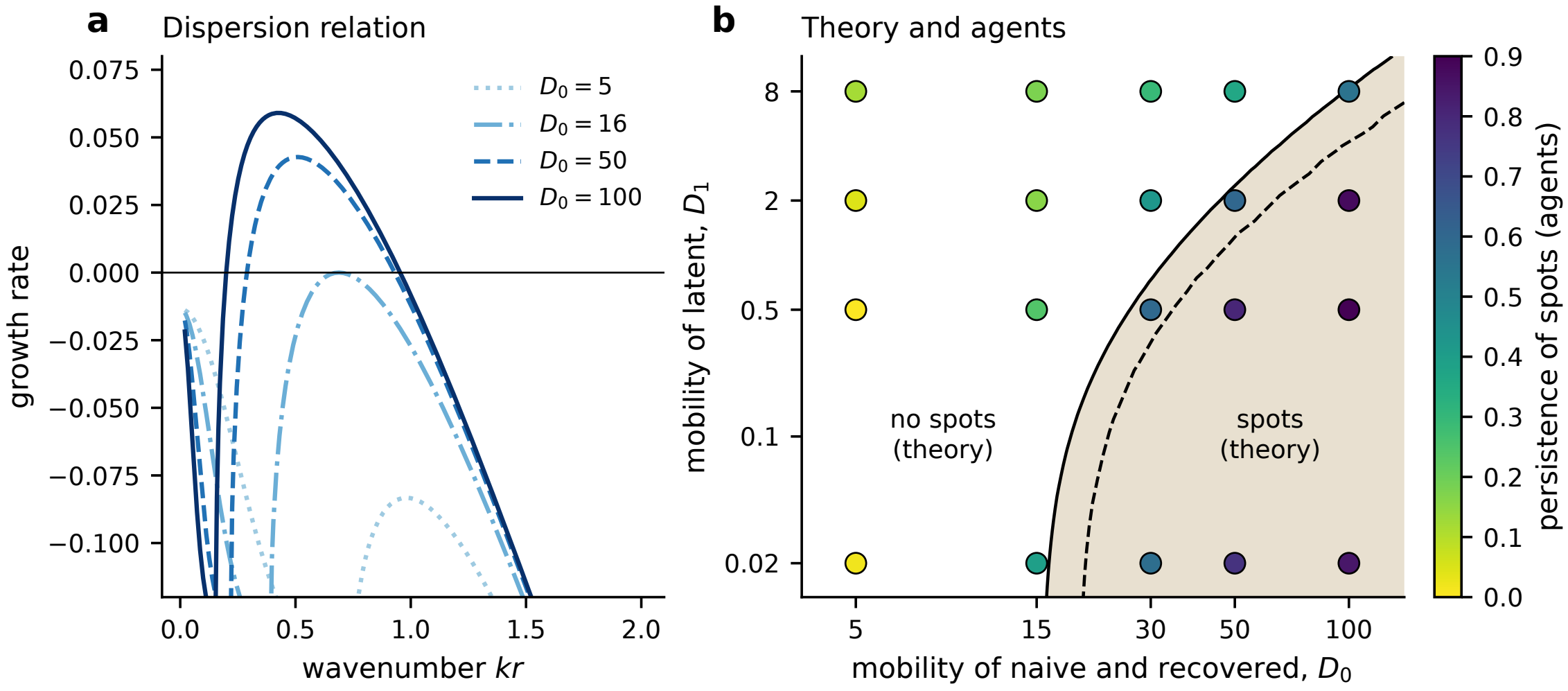


Figure S2: Theory and agents (set A, $D_I = 0$, $D_R = D_0$). (a) Largest growth rate against wavenumber for $D_1 = 0.02$. (b) Region with a stationary instability (shaded; dashed line: its boundary with the time step of the simulations) in the plane of mobilities, and persistence of the spots in the agent-based model (circles; means of three runs of 14 lifetimes, the first six discarded).

## S5 The plane of reinfection and reactivation

We vary $\sigma$ and $\theta$ with the other parameters of set A fixed (Fig. S3a). Four cases can be told apart. Without either route ($\sigma = \theta = 0$) latent hosts never become infectious and there is no endemic state, since $R_0 = \delta p = 1$. With reactivation alone the endemic state exists but is never patterned, as the theorem requires. With reinfection, with or without reactivation, there are spots if healthy hosts are fast enough, and the required mobility depends on both routes.

That dependence is not monotone in $\sigma$. For $D_0 = 50$ and weak reactivation, spots appear for very small $\sigma$ and disappear above $\sigma \simeq 0.61$; for $D_0 = 100$ the upper limit is 0.85. Equation (8) explains it: with $\delta$ fixed, a larger $\sigma$ raises $x$, hence the force of infection $a$, and lowers $m$. Reactivation has almost no effect while it is slower than natural mortality: for $\sigma = 0.35$ the threshold goes from $D_0^c = 16$ at $\theta = 0$ to 18 at $\theta = 0.2$. For larger $\theta$ the window shrinks, and for $D_0 = 50$ it closes at $\theta \simeq 2.2$. We scanned this plane for $D_0 = 50$ and 100 and for $\varepsilon = 0.04$ and 0.02 and found no oscillatory instability with $k > 0$. At $\varepsilon = 0.02$ a large part of it is unstable to the homogeneous oscillation that gives the outbreak cycles.

Simulations at 19 points of the plane agree. The persistence of the pattern is at least 0.71 at the six points with a positive growth rate, and at most 0.60 at the others. This last value belongs to a point on the boundary ($\sigma = 0.1$, $\theta = 2$, growth rate $-0.0006$); the next one is 0.49.

Spots also change how much infection there is. For $\sigma = 0.1$ and $\theta = 0.05$ the prevalence in the simulations is 0.030, against 0.018 in the homogeneous equilibrium. Where reinfection is weak, concentrating the infectious hosts makes the second contact more likely and raises the prevalence.

Changing $\sigma$ or $\theta$ changes the mechanism but also the amount of infection. To separate them we repeat the analysis adjusting $\delta$ at every point, so that the homogeneous prevalence is always that of set A (Fig. S3b). Only the prevalence is held fixed: the other classes and the force of infection $a = \delta i^*$ still vary.

The upper limit of the window disappears. For each $\theta$ there is now a single threshold, $\sigma_c(\theta)$, above which spots form. For $D_0 = 50$ it is nearly constant, between 0.05 and 0.06, for $\theta \leq 0.2$; it rises to 0.09 at $\theta = 1$, 0.20 at $\theta = 2$ and 0.51 at $\theta = 3$, and there are no spots at $\theta = 5$. At equal

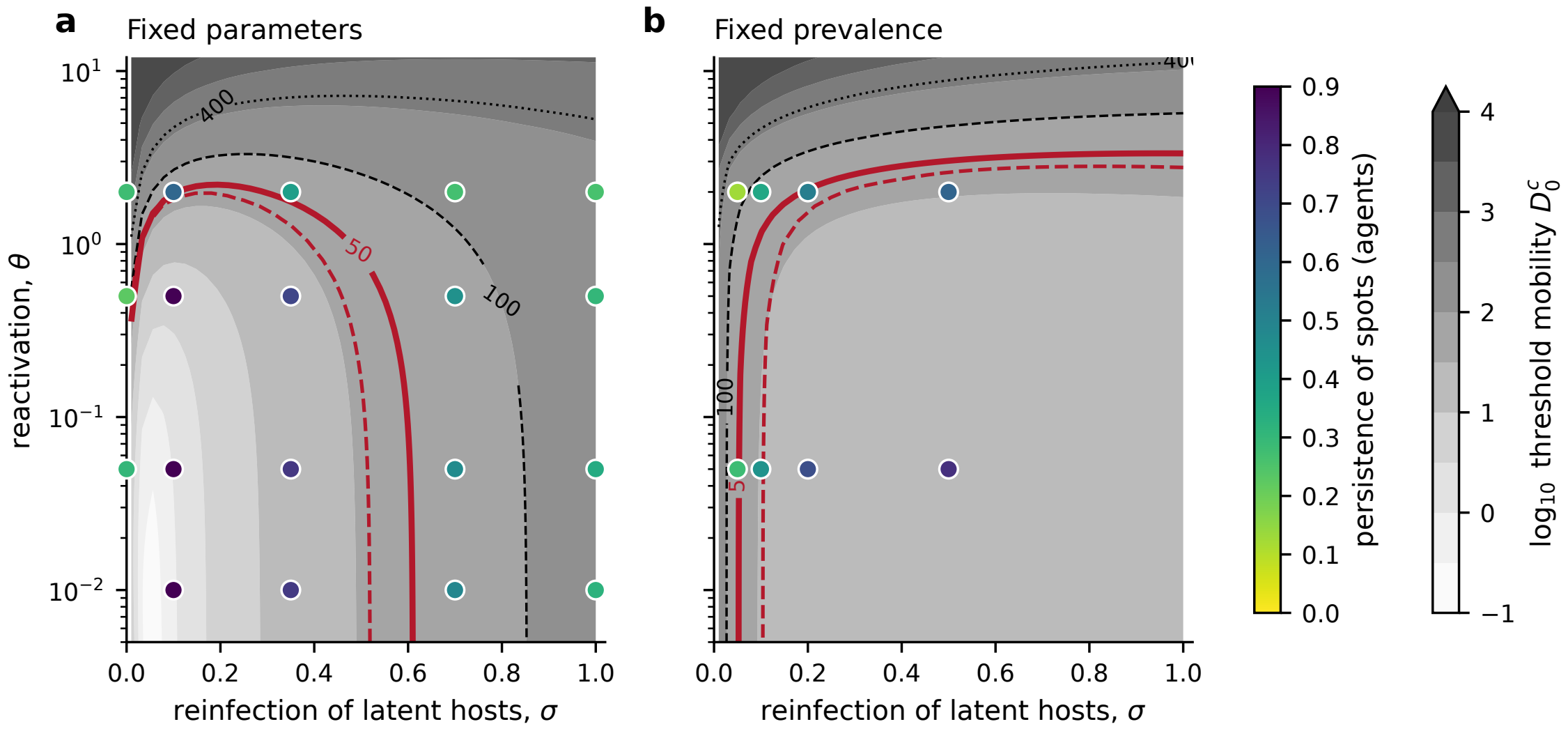


Figure S3: The plane of reinfection and reactivation (set A, $D_1 = 0.02$, $D_I = 0$, $D_R = D_0$). Grey scale: smallest mobility $D_0^c$ of healthy hosts with a stationary instability; lines: $D_0^c = 50$ (red), 100 (dashed) and 400 (dotted). With $D_0 = 50$ there are spots inside the red line in (a) and below and to the right of it in (b). Dashed red: boundary for $D_0 = 50$ with the time step of the simulations. Circles: persistence of the spots in the agent-based model with $D_0 = 50$ (two runs). (a) All other parameters fixed. (b) $\delta$ adjusted at each point so that the homogeneous prevalence is always $i^* = 0.0311$.

prevalence, therefore, reinfection favours spots and reactivation opposes them, and the loss of spots at strong reinfection in Fig. S3a is an effect of the equilibrium, not of the mechanism. The price is a wide range of $\delta$: weak reinfection needs very contagious hosts to keep the same prevalence ($\delta = 103$ for $\sigma = 0.05$, against 15.8 for $\sigma = 0.5$, both at $\theta = 0.05$).

The simulations reproduce the trend but not the exact boundary. The persistence of the spots grows with $\sigma$, from 0.28 to 0.77 at $\theta = 0.05$ and from 0.13 to 0.61 at $\theta = 2$. At $\sigma = 0.1$, $\theta = 0.05$, however, it is only 0.44 although the growth rate is clearly positive (0.024). There $\delta = 55$, so that one infectious host infects a given neighbour with a probability that is no longer small ($\delta/\bar{k} \simeq 0.27$), and the mean-field limit is less accurate. At a similar point ($\sigma = 0.1$, $p = 0.1$, $\delta = 52$) the correlation of the pattern after one lifetime rose from 0.59 to 0.80 with four times more agents per contact area, and only to 0.62 with a time step four times shorter.

# S6 How spots change over time

On a homogeneous torus a pattern can be shifted at no cost, so noise can make it drift, and a structure factor that is constant in time is compatible with spots that move, appear and disappear. The infection could persist because the same places stay infected or because it is regenerated in other places at the same characteristic distance.

**Measurements.** We ran simulations of 50 lifetimes, the first 10 discarded, three runs per case unless stated, and stored the number of infectious agents in a $64 \times 64$ grid 20 times per lifetime. Our main measure is the autocorrelation $C(\tau)$ of Eq. (3). We call memory time the lag $\tau_{1/2}$, in host lifetimes, at which $C = 1/2$. We also computed the correlation of the Fourier modes around the predicted wavelength, which is the structure factor $S(k, \tau)$ at its dominant $k$. Finally we located the spots as local maxima of the smoothed density above a threshold and linked them in time. Their displacement is robust, but the lifetime of a spot depends on the threshold, so

we give it as a range.

**Spots fluctuate around a slowly changing arrangement.** In set A the memory time is 4.8 lifetimes, more than 100 infectious periods and several times the mean lifetime of a host (Fig. S4a–c). The arrangement as a whole lasts longer: the modes around the dominant wavelength need about 10 lifetimes to lose half of their correlation. Individual spots are more short-lived. Their median lifetime is between 1.5 and 2.4 lifetimes, depending on the threshold, and about 0.3 new ones appear per spot and lifetime. The paths cluster around a few places (Fig. S4b), which suggests that spots often fade and form again nearby and would reconcile the two scales. While they exist they hardly move: the root-mean-square displacement after two lifetimes is $2.7\,r$, about a fifth of their spacing. The answer to the question above is thus both, at different scales: the same places stay infected for several lifetimes, and over tens of lifetimes the pattern reorganises while its characteristic distance is kept.

Strong spots are practically pinned. For $\sigma = 0.1$, where the growth rate is 2.5 times larger, $C$ is still 0.8 after 10 lifetimes, the displacement after two lifetimes is $0.9\,r$, and at the intermediate threshold 0, 1 and 6 new spots appeared in the three runs in 40 lifetimes.

**Does reactivation renew the spots?** Since reactivation can create infectious hosts away from the spots, one could expect it to shorten their memory. At fixed $\sigma = 0.35$ it does: $\tau_{1/2}$ falls from 4.8 to 1.0 lifetimes when $\theta$ goes from 0.05 to 2, and at fixed prevalence from 4.8 to 1.8 (Fig. S4d). But reactivation also brings the system closer to the threshold, where any pattern is weaker and more exposed to noise. To separate the two effects we took $\theta = 0.05$ and reduced the mobility of healthy hosts until the growth rate, in the simulated scheme, was the same as with $\theta = 1$ or $\theta = 2$ at fixed prevalence, with six runs per case. The memory time was then 2.1 and 1.4 lifetimes, shorter, not longer, than the 2.9 and 1.8 with strong reactivation. Matching the growth rates of the theory in continuous time instead gives 1.8 and 1.1, and the same conclusion. The comparison is not perfect, because a lower mobility also shortens the wavelength (from 12.6 to $10.5\,r$ in the first case). It gives, however, no support to the idea that reactivation renews the spots in itself. The data are consistent with a simpler reading: it shortens the memory by weakening the instability.

**The role of noise.** We varied $\bar{k}$ between 50 and 400, with $N = 800\,\bar{k}$, so that the size of the system in contact radii did not change (two runs for $\bar{k} = 400$). The memory time grows from 1.3 to 12 lifetimes, approximately in proportion to $\bar{k}$ (Fig. S4e), whereas the pattern of the deterministic equations is almost still, with $C = 0.91$ after 20 lifetimes. The loss of memory is therefore caused by demographic noise. The proportionality is what one expects if noise made the pattern wander as a whole, with a diffusivity inversely proportional to the number of agents, but it does not demonstrate that mechanism. The disappearance and reappearance of spots and the fluctuations of their shape also reduce the correlation, and our measurements do not separate these contributions. In Fig. S4b spots appear and vanish more than they travel, which suggests that the first of them is important.

## S7 Normalisation of contacts

If hosts have a fixed number of contacts regardless of local density, the exposure must be divided by the actual number of neighbours, $\lambda = \delta\,(w * i)/(w * n)$. Spots are slightly denser than the rest of the system (the total density around an infectious agent is 1.08 times the mean), so this weakens them. For $\sigma_R = 0$, $D_0 = D_R \to \infty$ and $D_1 = D_I = 0$, the same calculation as in Theorem 1(i) gives an instability at long wavelengths if and only if

$$(1 - i^*)(1 + m) - \frac{\kappa(1 + \theta)s_1^*}{b} > 1. \tag{S2}$$

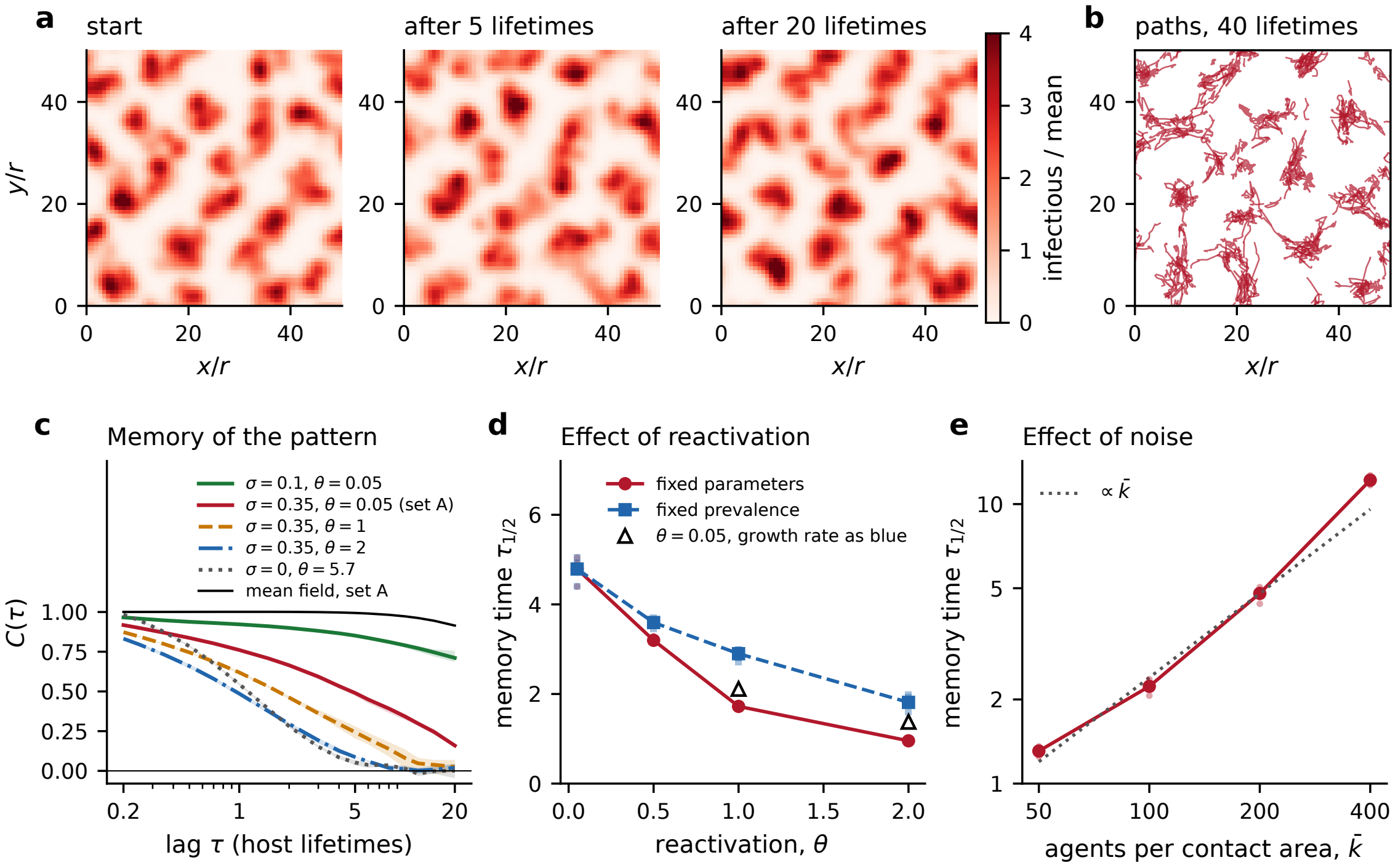


Figure S4: Spots over time. (a) Smoothed density of infectious agents in one run of set A with $D_0 = D_R = 50$, $D_1 = 0.02$, $D_I = 0$. (b) Paths of the centres of the spots during 40 lifetimes of the same run. (c) Autocorrelation of the pattern; bands: range of three runs; black: mean-field equations. (d) Memory time against reactivation for $\sigma = 0.35$, at fixed parameters and at fixed prevalence. Triangles: $\theta = 0.05$ with $D_0$ reduced to 27.6 and 21.0, which gives the same growth rate in the simulated scheme as the blue squares at $\theta = 1$ and 2 (six runs for these four cases). (e) Memory time against the number of agents per contact area, at constant system size; dotted: proportionality. Small symbols in (d, e): single runs.

Unlike $m > 0$, this is not always satisfied: reinfection must be strong enough. We checked (S2) against the eigenvalues in 2000 random parameter sets without finding a discrepancy. Sets A and B satisfy it. For set A with $D_1 = 0.02$ the threshold rises from $D_0 = 16.2$ to 38.4, and the simulations show spots that are less persistent at every mobility but otherwise similar (Fig. S5a). In set B the infection persisted in all 3 runs with $D_0 = 100$ and in all 3 with $D_0 = 200$, started from a naive population without reactivation.

## S8 Reinfection of recovered hosts

Does the formation of spots depend on assuming that recovered hosts cannot be reinfected? Part (i) of Theorem 1 does not need $\sigma_R = 0$.

**Proposition S1.** *Let $\sigma_R \geq 0$, $\sigma > 0$ and $p < 1$, and let the endemic state be stable against homogeneous perturbations. For all finite $D_1, D_I \geq 0$ the endemic state has a stationary instability at some $k > 0$ if $D_0$ and $D_R$ are both large enough.*

*Proof.* When $D_0, D_R \to \infty$ at fixed $k > 0$, perturbations of $s_0$ and $r$ vanish and both classes act as a uniform pool of effective density $u = s_0^* + \sigma_R r^*$. The equations for $s_1$ and $i$ are those of the model with $\sigma_R = 0$ and $s_0^*$ replaced by $u$, and so is Lemma 2, whose proof only uses them. The determinant of the remaining $2 \times 2$ matrix is $BC - \hat{w}[G + \sigma\delta s_1^*(\kappa + D_1 k^2)]$, with

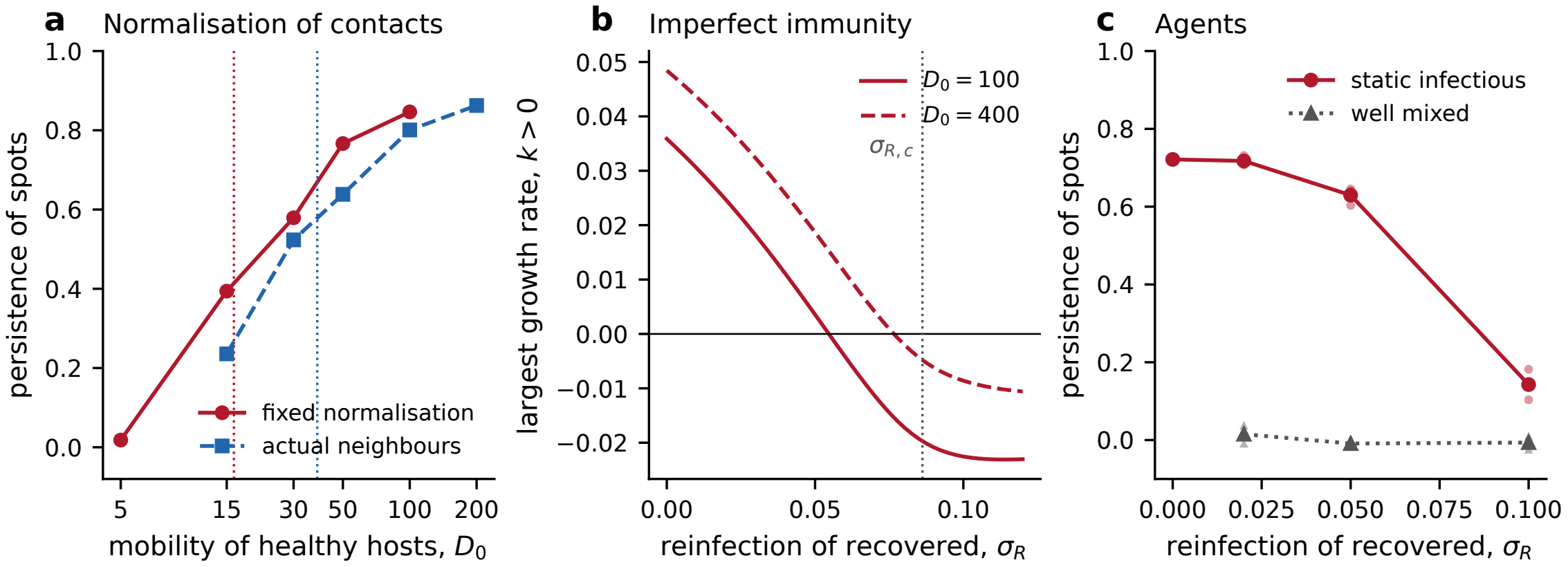


Figure S5: Normalisation and imperfect immunity. (a) Persistence of the spots against the mobility of healthy hosts when the exposure is divided by the mean or by the actual number of neighbours (set A, $D_1 = 0.02$); dotted lines: linear thresholds. (b) Largest growth rate at $k > 0$ against the reinfection efficacy of recovered hosts (set B, $D_1 = 0.02$); dotted line: threshold $\sigma_{R,c}$ of the well-mixed model. (c) Persistence of the spots in the agent-based model for the same set with $D_0 = 100$, and in the well-mixed control.

$G = b + \delta p u D_1 k^2$. It tends to $-bm < 0$ as $k \to 0$, so there is a positive real eigenvalue at small $k$, and by continuity also for large finite $D_0$ and $D_R$. $\square$

Part (ii) of Theorem 1 does not extend to $\sigma_R > 0$: with $\sigma = 0$ but $\sigma_R > 0$, slow recovered hosts can play the role of latent ones, and we found stationary instabilities in 58 of 1500 random samples. The necessary ingredient is therefore the reinfection of some class of previously infected hosts that stays near the spot.

At finite mobility the effect of $\sigma_R$ is strong. In the well-mixed model this is the ingredient that destroys the outbreak cycles, above $\sigma_{R,c} = 1/[\delta - (1-p)/\sigma]$, which is 0.086 for set B [3]. It also acts against spots (Fig. S5b,c). With $\sigma_R$ the force of infection grows, $m$ decreases, and the growth rate of the spatial mode vanishes at $\sigma_R \simeq 0.055$ for $D_0 = 100$ and 0.077 for $D_0 = 400$. In the simulations with $D_0 = 100$ the persistence of the spots falls from 0.72 at $\sigma_R = 0$ to 0.63 at 0.05 and to 0.14 at 0.1, where the distribution is almost uniform. In the plane of Fig. S3a a small $\sigma_R$ narrows the window of $\sigma$ from above: for $D_0 = 50$ and $\theta = 0.05$ its upper limit falls from 0.6 to 0.42 for $\sigma_R = 0.02$ and to 0.26 for $\sigma_R = 0.04$. Spots thus survive if recovered hosts have a few per cent of the susceptibility of naive ones, and are lost at about 5–10% of it. Spots are not needed for persistence in that case: for $\sigma_R \geq 0.02$ the infection also persisted in the well-mixed control, with a prevalence that grows steeply with $\sigma_R$. Spots therefore matter most when recovery protects well. This is a real limitation of the mechanism. In tuberculosis the available evidence points the other way, since treated patients have a higher rate of disease after reinfection than the general population [4].

## S9 Slow instead of immobile infectious hosts

Infectious hosts are rarely immobile. If they diffuse with $D_I > 0$, the quadratic term of $\hat{w}$ in the expansion that leads to (A.4) is replaced by $(1/8 + D_I)k^2$ and the threshold becomes

$$D_0^c(D_I) \simeq (1 + 8D_I)\, D_0^c(0), \tag{S3}$$

within 5% of the exact value for set A with $D_1 = 0$ and within 11% in the other two cases tested ($c = 0.6$, see below, and $\sigma = 0.1$). For large mobilities spots need $D_I/D_0 \lesssim 1/(8D_0^c(0))$. The contrast this demands depends on the infection. For set A it is large: $D_I$ must be below about

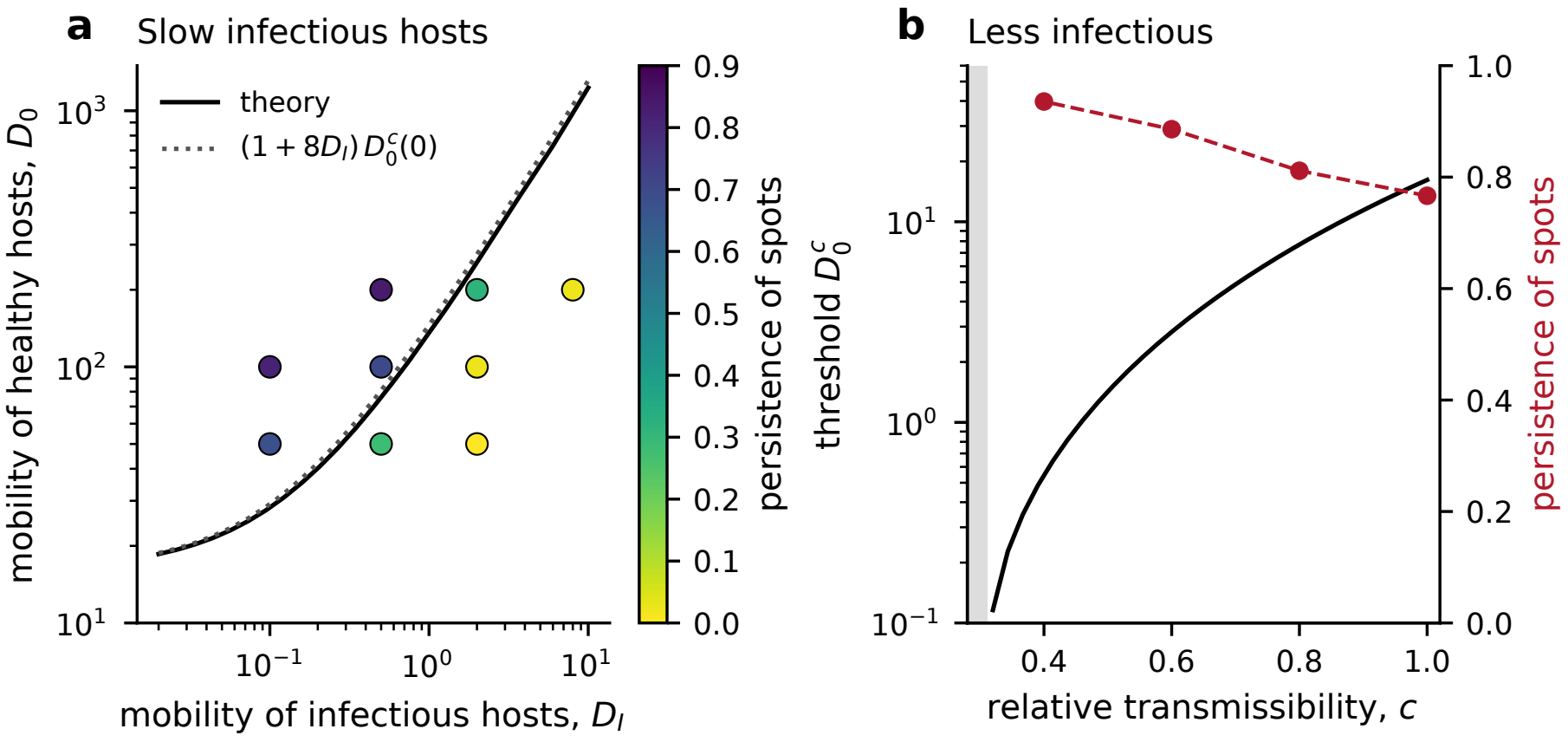


Figure S6: Sensitivity to other assumptions (set A, $D_1 = 0.02$, $D_R = D_0$). (a) Threshold mobility of healthy hosts against that of infectious hosts; dotted: Eq. (S3) with the value for $D_I = 0$; circles: agent-based model (two runs). (b) Threshold for $D_I = 0$ (black, left axis) and persistence of the spots in the agent-based model with $D_0 = 50$ (red, right axis; three runs) when infectious hosts transmit at a reduced rate $c\delta$; shaded: no endemic state.

0.8% of $D_0$, that is, infectious hosts must travel about 11 times less far than healthy ones in the same time. For $\sigma = 0.1$, where $D_0^c(0) = 0.8$, about 17% is enough, or 2.4 times less far. The simulations follow the boundary (Fig. S6a): the persistence of the spots is 0.68 or more at the four points where theory predicts them and 0.32 or less at the other five.

## S10 Less infectious hosts

So far an immobile infectious host keeps all its contacts, which is questionable if illness also reduces contacts or their duration. Let all infectious hosts transmit at a rate reduced by a factor $c$, that is, $\delta \to c\delta$. The theorem applies without changes as long as the endemic state exists ($c \geq 0.31$ for set A). Contrary to what one might expect, spots form more easily: the threshold mobility falls from 16 at $c = 1$ to 2.8 at $c = 0.6$ and 0.5 at $c = 0.4$, because the force of infection decreases, and the persistence of the pattern in the simulations rises from 0.77 to 0.94 (Fig. S6b). At $c = 0.4$ the basic reproduction number is 0.76. Started from the endemic state with $D_0 = 50$, the population with immobile infectious hosts kept a prevalence of 0.030 in 3 of 3 runs, whereas in the well-mixed control it fell to $10^{-4}$. In set B without reactivation, with $c = 0.8$ and $c = 0.6$, the infection persisted in 6 of 6 runs with immobile infectious hosts and was lost in 6 of 6 well-mixed ones. These runs start from the endemic state; with $R_0 < 1$ a few cases do not invade a well-mixed naive population, although spots can make it possible (Section 6.2).

## S11 Two routes to persistence

Both spots and reactivation can prevent extinction. To separate their contributions we simulated the plane of $\sigma$ and $\theta$ with the parameters of set A and $\varepsilon = 0.02$, starting from the homogeneous endemic state, with two assignments of mobility: well mixed ($D = 100$ for all) and immobile infectious hosts with fast healthy ones ($D_0 = D_R = 100$, $D_1 = 0.02$, $D_I = 0$). Figure S7 shows in how many runs there was at least one infectious host at all times, and the share of time without any. At $\theta = 0$ a moment without infectious hosts is extinction; at $\theta > 0$ the infection can return from the latent class.

With $N = 4 \times 10^4$ the two routes are easy to tell apart. In the well-mixed population the infection was lost in every run without reactivation. With $\theta = 0.01$ it comes back after each silence, but for $0.2 \leq \sigma \leq 1$ there are no infectious hosts for between 33% and 60% of the time. Among the values simulated, presence is uninterrupted for every $\sigma$ only from $\theta = 0.2$ on. With immobile infectious hosts it was uninterrupted in all runs with reinfection, whatever the value of $\theta$, zero included. The only interrupted case was $\sigma = 0$, $\theta = 0.01$, where there are no spots and the prevalence is very low.

Spots and persistence are nevertheless different things, and a smaller population shows it ($N = 10^4$, a system of side $12.5\,r$):

- *Conditions for spots, but extinction.* For $\sigma = 0.1$ and $\theta \leq 0.01$ the growth rate of the spatial mode is the largest of those simulated at this size, yet there was no uninterrupted run among 12. The preferred wavelength is $25.8\,r$, twice the side of the system. Shorter modes that fit are also unstable, so this is not a linear effect; a likely explanation is that the system holds a single spot and, when that spot dies out, there is no other to restart the infection.

- *No spots, but persistence.* For $\sigma = 0$ and $\theta = 0.2$ there are no spots and the infection was present at all times in all runs, with either mobility.

- *Reactivation protects better than spots.* For $\sigma = 0.1$ and $\theta = 0.05$ the well-mixed population kept the infection in 6 of 6 runs and the one with immobile infectious hosts in 1 of 6.

- *Spots protect better than reactivation.* For $\sigma \geq 0.35$, with a wavelength of $18\,r$ or less, presence was uninterrupted in all 72 runs with immobile infectious hosts and in none of the 72 well-mixed ones.

Where both act together we found no sign of synergy beyond this: once spots are present, adding reactivation changes neither the prevalence nor the persistence appreciably, up to the values of $\theta$ that start to dissolve the spots.

The effect of spots on prevalence is largest where reinfection is weak. For $\sigma = 0.05$, $\theta = 0.01$ and $N = 4 \times 10^4$ the mean prevalence is 0.016 with immobile infectious hosts and 0.002 in the well-mixed population, eight times lower.

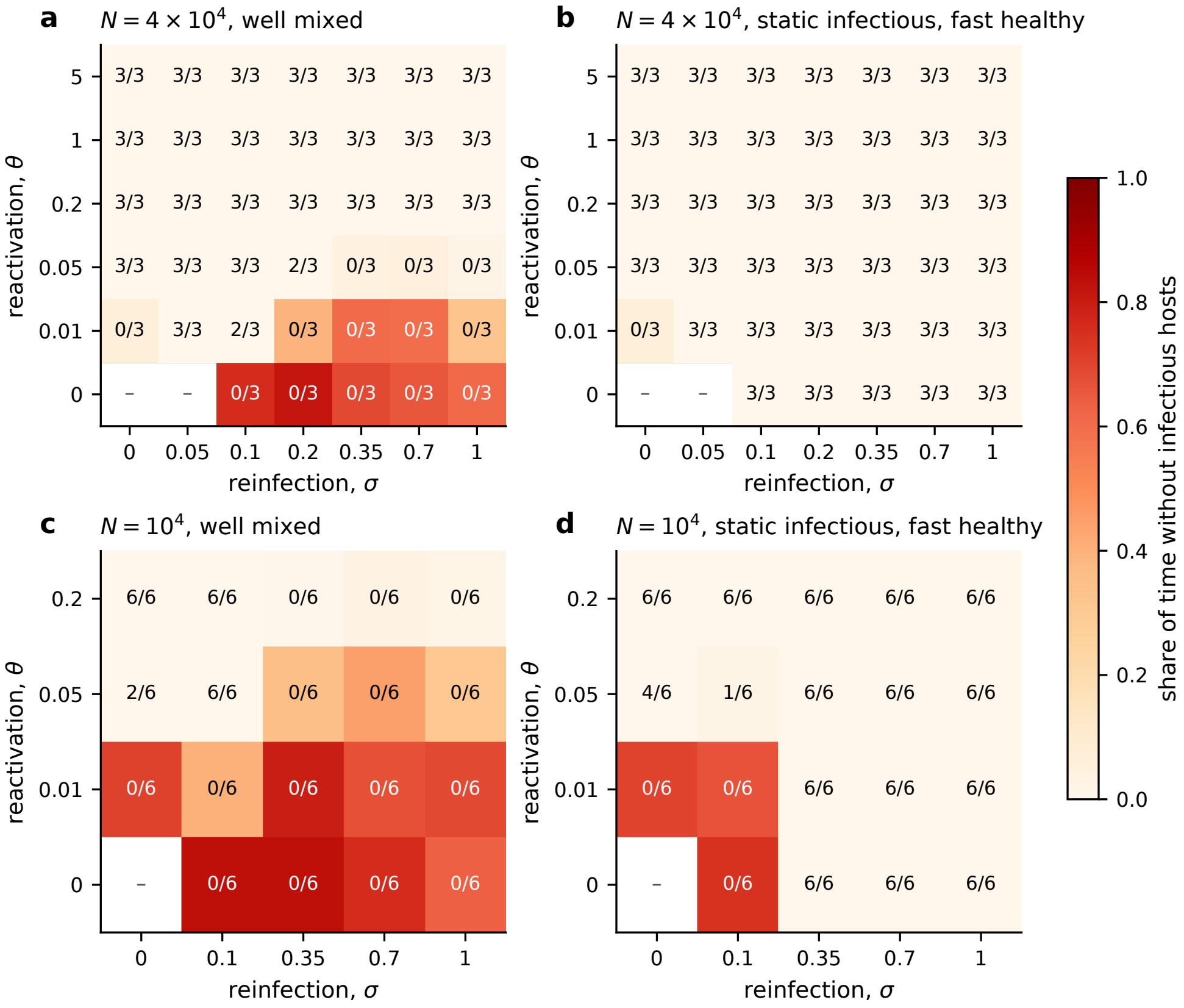


Figure S7: Persistence in the plane of reinfection and reactivation (set A with $\varepsilon = 0.02$, 15 lifetimes, homogeneous endemic start). Colour: mean share of time without infectious hosts. Numbers: runs in which infectious hosts were present at all times. (a, c) Well mixed, $D = 100$. (b, d) Immobile infectious hosts, $D_0 = D_R = 100$, $D_1 = 0.02$. Dashes: no endemic state.


\end{document}